\documentclass[twocolumn]{aastex701}
\usepackage{amsmath}
\usepackage{graphicx}
\hypersetup{colorlinks=true,allcolors=blue}

\graphicspath{{./}{figures/}{fig/}}

\begin{document}

\title{The SpecCLIP Gaia DR4 Catalog I: Model Adaptation, Stellar Atmospheric Parameters, and Chemical Abundances}

\author[0009-0007-5610-6495]{Hongrui Gu}
\altaffiliation{These authors contributed equally to this work.}
\affiliation{School of Astronomy and Space Science, University of Chinese Academy of Sciences, Beijing 101408, People's Republic of China}
\affiliation{National Astronomical Observatories, Chinese Academy of Sciences, Beijing 100101, People's Republic of China}
\email{guhr@bao.ac.cn}

\author[0009-0008-7479-0742]{Bowen Zhang}
\altaffiliation{These authors contributed equally to this work.}
\affiliation{National Astronomical Observatories, Chinese Academy of Sciences, Beijing 100101, People's Republic of China}
\affiliation{School of Astronomy and Space Science, University of Chinese Academy of Sciences, Beijing 101408, People's Republic of China}
\email{zhangbw@bao.ac.cn}

\author[0000-0003-3250-2876]{Yang Huang}
\affiliation{School of Astronomy and Space Science, University of Chinese Academy of Sciences, Beijing 101408, People's Republic of China}
\affiliation{National Astronomical Observatories, Chinese Academy of Sciences, Beijing 100101, People's Republic of China}
\email{huangyang@ucas.ac.cn}

\author[0009-0006-7556-8401]{Chuanjie Zheng}
\affiliation{School of Astronomy and Space Science, University of Chinese Academy of Sciences, Beijing 101408, People's Republic of China}
\email{zhengchuanjie@ucas.ac.cn}

\author[0000-0002-8328-1447]{Xiaosheng Zhao}
\affiliation{Department of Physics and Astronomy, Johns Hopkins University, Baltimore, MD 21218, USA}
\email{xzhao113@jh.edu}

\author[0009-0008-5286-1060]{Shunhong Deng}
\affiliation{School of Astronomy and Space Science, University of Chinese Academy of Sciences, Beijing 101408, People's Republic of China}
\email{dengshunhong26@mails.ucas.ac.cn}

\author[0009-0002-6876-4851]{Qikang Feng}
\affiliation{Department of Astronomy, School of Physics, Peking University, Beijing 100871, People's Republic of China}
\affiliation{Kavli Institute for Astronomy and Astrophysics, Peking University, Beijing 100871, People's Republic of China}
\email{2201110285@stu.pku.edu.cn}

\author[0000-0002-9796-1507]{Shenglan Sun}
\affiliation{Department of Astronomy, School of Physics, Peking University, Beijing 100871, People's Republic of China}
\affiliation{Kavli Institute for Astronomy and Astrophysics, Peking University, Beijing 100871, People's Republic of China}
\email{sunshenglan@pku.edu.cn}

\author[0009-0001-0604-072X]{Ruizheng Jiang}
\affiliation{State Key Laboratory of Radio Astronomy and Technology, Purple Mountain Observatory, CAS
No.10 Yuanhua Road, Qixia District, Nanjing 210023, China}
\email{rzjiang@pmo.ac.cn}

\author[0000-0002-8669-5370]{Dongwei Fan}
\email{fandongwei@nao.cas.cn}
\affiliation{National Astronomical Observatories, Chinese Academy of Sciences, 20A Datun Road, Beijing 100101, People’s Republic of China}
\affiliation{National Astronomical Data Center, 20A Datun Road, Beijing 100101, People’s Republic of China}

\author[0009-0000-8769-3142]{Yangming Lin}
\affiliation{CAS Key Laboratory of Optical Astronomy, National Astronomical Observatories, Chinese Academy of Sciences\\ 
Beijing 100101, People's Republic of China}
\email{linym@bao.ac.cn}

\author[0000-0003-4573-6233]{Timothy C. Beers}
\affiliation{Department of Physics and Astronomy, University of Notre Dame, Notre Dame, IN 46556, USA 
Joint Institute for Nuclear Astrophysics—Center for the Evolution of the Elements (JINA-CEE), USA}
\email{}

\author[0000-0001-8424-1079]{Kai Xiao}
\affiliation{National Astronomical Observatories, Chinese Academy of Sciences, Beijing 100101, People's Republic of China}
\email{xiaokai@ucas.ac.cn}

\author[0000-0002-2874-2706]{Jifeng Liu}
\affiliation{National Astronomical Observatories, Chinese Academy of Sciences, Beijing 100101, People's Republic of China}
\affiliation{School of Astronomy and Space Science, University of Chinese Academy of Sciences, Beijing 101408, People's Republic of China}
\email{jfliu@nao.cas.cn}

\correspondingauthor{Yang Huang}
\email{huangyang@ucas.ac.cn}

\begin{abstract}
We present a catalog of stellar atmospheric parameters, chemical abundances, and interstellar extinction for over 1.45 billion stars in Gaia Data Release 4, derived from Gaia XP spectra using SpecCLIP. We validate the derived parameters against independent reference data sets and demonstrate the scientific utility of the catalog. Comparisons with GALAH yield scatters of 116~K, 0.138~dex, 0.073~dex, 0.066~dex, and 0.083~dex in $T_{\rm eff}$, log~$g$, [Fe/H], [$\alpha$/Fe], and [C/Fe], respectively. Further validation using ultra-wide binaries and Galactic star clusters, together with comparisons against metallicity estimates from the Pristine survey, supports the reliability of the SpecCLIP metallicity estimates across a broad range of stellar parameters, extending down to $\simeq-3.5$~dex. The XP-based reddening estimates also achieve a precision generally better than 0.02~mag in $E(G_{\rm BP}-G_{\rm RP})$ for stars with high signal-to-noise XP spectra. Comparisons with dedicated [C/Fe] estimation methods suggest that SpecCLIP provides reliable carbon abundance estimates and effectively identifies carbon-enhanced metal-poor stars. We further establish empirical relations that characterize the uncertainties in $T_{\rm eff}$, $\log g$, and [Fe/H] as a function of the mean signal-to-noise ratio of the XP spectra. This catalog provides an unprecedented resource for detailed studies of the structure, formation, and evolution of the Milky Way.

\end{abstract}


\section{Introduction}

Large-scale spectroscopic and spectro-photometric surveys have
revolutionized stellar astrophysics and Galactic archaeology
by providing atmospheric parameters, chemical abundances,
radial velocities, distances, and extinction estimates
for millions of stars. Major spectroscopic programs,
including LAMOST~\citep{2012RAA....12..723Z,2012RAA....12.1197C,2015RAA....15.1095L},
APOGEE~\citep{2015ApJS..219...12A,2017AJ....154...94M},
GALAH~\citep{2015MNRAS.449.2604D,2021MNRAS.506..150B,2025PASA...42...51B},
and the DESI Milky Way Survey~\citep{2016arXiv161100036D,2023ApJ...947...37C},
have delivered homogeneous stellar parameters and chemical
abundances for a large numbers of stars, enabling
detailed investigations of Galactic stellar populations,
structure, and chemical evolution
~\citep{2015ApJ...808..132H,2016ARA&A..54..529B,2022Natur.603..599X,2025ApJ...988L..70W}.
Among these measurements, effective temperature, surface
gravity, and metallicity are fundamental to characterizing
stellar properties and evolutionary states, while elemental
abundances preserve the chemical signatures of the
interstellar medium from which stars formed. Together,
these stellar labels provide the foundation for
reconstructing the formation history, structure, and
chemo-dynamical evolution of the Milky Way
~\citep{2002ARA&A..40..487F,2020ARA&A..58..205H,2017MNRAS.467.1140J,2026MNRAS.546ag035C}.

Despite their remarkable achievements, existing spectroscopic surveys have characterized only a tiny fraction of the Galactic stellar population. The Milky Way contains hundreds of billions of stars~\citep{2016ARA&A..54..529B}, yet even the largest spectroscopic surveys have provided reliable stellar parameters for only millions to tens of millions of stars (Table~\ref{tab:survey_size}). This disparity remains a fundamental challenge for Galactic studies, limiting our ability to comprehensively and homogeneously characterize stellar populations across the disk, bulge, and halo. Bridging this gap requires approaches capable of delivering stellar parameters with spectroscopic-level precision for vastly larger samples, with substantially improved spatial coverage and completeness.

\begin{table}[ht]
\centering
\caption{Major Milky Way spectroscopic surveys.}
\label{tab:survey_size}
\setlength{\tabcolsep}{3pt}
\begin{tabular}{@{}lcc@{}}
\hline
Survey & Unique Stars &Major Sky Coverage \\
\hline
LAMOST DR13 LRS & $\sim6.2\times10^{6}$ & Northern sky \\
APOGEE DR19      & $\sim1\times10^{6}$ & Northern sky \\
GALAH DR4        & $\sim9\times10^{5}$ & Southern sky \\
DESI DR1 MWS     & $\sim4.6\times10^{6}$ & Northern sky \\
\hline
\end{tabular}

\par\tablecomments{The source counts are approximate values for the listed
public releases. Relevant survey and release references are
\citet{2012RAA....12..723Z,2015RAA....15.1095L} for LAMOST,
\citet{2017AJ....154...94M} for APOGEE,
\citet{2025PASA...42...51B} for GALAH DR4, and
\citet{2026AJ....171..285D,2026OJAp....955260K} for DESI DR1. For DESI, the value corresponds
to the approximately $4.6$ million unique sources spectroscopically
classified as stars in the DR1 stellar catalog.}

\vspace{1mm}
\end{table}

The fourth data release (DR4) of the {\it Gaia} mission
\citep{2016A&A...595A...1G,2023A&A...674A...1G,SCGaiaDR4}
has opened a new avenue for overcoming these limitations
by providing low-resolution BP/RP (XP) spectra for about 1.8 billion sources across the sky
\citep{SCMontegriffo26}. Despite their much lower spectral resolution compared to conventional ground-based spectroscopy, Gaia XP spectra offer unique advantages for stellar population studies, owing to their all-sky coverage, homogeneous calibration, and availability alongside Gaia astrometry and photometry. Previous studies have demonstrated that XP spectra encode substantial information about stellar atmospheric parameters, metallicities, chemical abundance ratios, and interstellar extinction, which can be extracted through data-driven and forward-modeling approaches \citep[e.g.,][]{2023ApJS..267....8A,2023MNRAS.524.1855Z,2024MNRAS.531.2126F,2025ApJS..277....7H}. These advances demonstrate that the limitations of low spectral resolution can be partly overcome by combining precise spectrophotometry with data-driven methods trained on reliable spectroscopic stellar labels. Stellar parameters and extinction estimates derived from Gaia XP spectra have already had a profound impact on Galactic astronomy, enabling studies ranging from mapping the chemo-dynamical structure of the Milky Way and uncovering ancient stellar populations in the Galactic bulge to identifying extremely metal-poor stars, tracing the Galactic metallicity distribution, and mapping spatial variations in the interstellar dust extinction curve in three dimensions \citep[e.g.,][]{2022ApJ...941...45R,2023ApJS..267....8A,2025A&A...695A.112V,2025Sci...387.1209Z}. These achievements highlight the power of Gaia XP spectra in probing the structure, formation, and evolution of the Milky Way and its interstellar medium.

SpecCLIP is a foundation model for stellar spectroscopy that uses contrastive learning to align the embeddings of Gaia XP and LAMOST low-resolution spectra of the same star \citep{SCZhao26}. The CLIP-pr model variant adopted here is designed to achieve cross-survey alignment while retaining survey-specific spectral information.
A key advantage of SpecCLIP is its ability to combine the rich spectral information from LAMOST with the unprecedented all-sky coverage of Gaia XP, effectively transferring spectroscopic knowledge to a vastly larger stellar population. While the original SpecCLIP study focused primarily on model development, training methodology, and initial performance across downstream tasks, fully realizing its scientific potential requires application to the latest Gaia data release, systematic validation of the inferred parameters against independent data sets, and demonstrations of their utility in studies of Galactic structure, stellar populations, and interstellar dust.

In this work, we apply SpecCLIP to the newly released Gaia DR4 XP spectra to infer stellar atmospheric parameters, chemical abundances, interstellar reddening, and asteroseismic parameters (the latter only for red giant stars). We validate the inferred parameters against external reference catalogs not used in model training and further assess their internal consistency using Galactic star clusters and wide binary systems, whose members are expected to share common chemical compositions. These tests enable a systematic characterization of offsets, random scatter, parameter-dependent biases, and potential limitations across a broad range of stellar types, metallicities, and magnitudes.

Finally, we present the distributions of hundreds of millions of stars in stellar parameter space, illustrating the enormous scientific potential of the SpecCLIP catalog. Building on this catalog, Deng et al.~(2026, submitted) derive Bayesian distance estimates for stars with Gaia XP spectra by incorporating Gaia DR4 parallaxes.  Feng et al.~(2026, submitted) combine SpecCLIP metallicity and reddening estimates with stellar evolutionary models to infer stellar masses, radii, and ages. Sun et al.~(2026, submitted) construct a sample of metal-poor red giant stars with reliable distance estimates, extending beyond 100~kpc and providing valuable tracers of the Galactic halo. Zhang et al.~(2026, submitted) combine these distances with SpecCLIP estimates of $E(G_{\rm BP}-G_{\rm RP})$ to construct one of the most precise three-dimensional dust maps of the Milky Way to date. Together, these companion studies demonstrate the potential of the SpecCLIP catalog as a foundation for a broad range of investigations in stellar astrophysics, Galactic archaeology, and the interstellar medium.

\begin{figure*}[!tp]
\centering
\includegraphics[width=.975\linewidth]{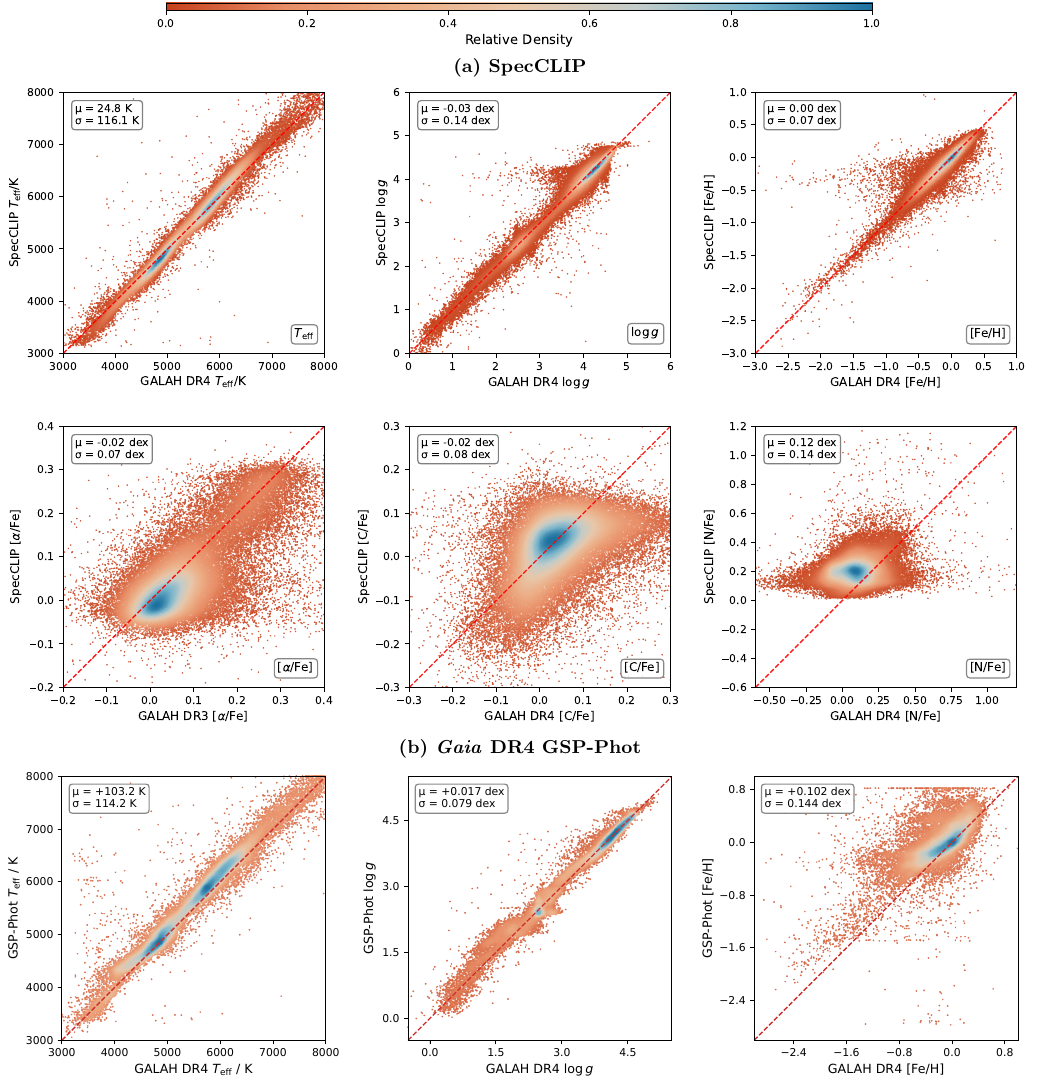}
\caption{Comparison of XP estimates with GALAH.
(a) SpecCLIP estimates of $T_{\rm eff}$, $\log g$, and [Fe/H] (first row)
and [$\alpha$/Fe], [C/Fe], and [N/Fe] (second row) for all valid matches.
(b) \textit{Gaia} DR4 GSP-Phot estimates of $T_{\rm eff}$, $\log g$, and [Fe/H]
for stars common to all three catalogs (bottom row).
The reference values are from GALAH DR3 for [$\alpha$/Fe] and DR4 for all other quantities.
Each panel shows 50,000 randomly selected stars, with color indicating relative density.
Red dashed lines mark equality. The annotations give the mean and standard deviation of
the XP minus GALAH residuals after iterative $3\sigma$ clipping of the full comparison sample for each panel.}
\label{fig:xp_galah}
\end{figure*}

Section~\ref{sec:data} describes the training and comparison samples.
Section~\ref{sec:xp_models} outlines the application of SpecCLIP to \textit{Gaia} DR4 XP spectra.
Section~\ref{sec:compare} presents the validation of the inferred parameters using independent reference samples, star clusters, and wide binary systems.
Section~\ref{sec:additional_applications} illustrates the scientific potential of the catalog.
Finally, Section~\ref{sec:summary} summarizes our main results.

\section{Data}\label{sec:data}

The data used in this work can be divided into three categories: the Gaia DR4 observations to which SpecCLIP is applied, the reference samples used for model training, and the comparison samples used to validate the inferred parameters and calibrate their uncertainties. The validation samples include external stellar parameter catalogs, Galactic star clusters, and wide binary systems, allowing us to assess both the accuracy and internal consistency of the SpecCLIP estimates.

\subsection{Gaia DR4 Data}\label{sec:basic_data}

The primary data set consists of the BP/RP (XP) spectra released in Gaia DR4~\citep{SCGaiaDR4}. In addition to the XP spectra, we make use of the astrometric measurements from Gaia DR4 \citep{2026arXiv261203167H}, including right ascension, declination, parallaxes, proper motions, and their associated uncertainties, as well as photometric measurements in the $G$, $G_{\rm BP}$, and $G_{\rm RP}$ bands.

\subsection{Training Data}\label{sec:scdata}

We cross-match the original SpecCLIP reference samples~\citep{SCZhao26} with Gaia DR4 XP spectra. The reference labels are drawn primarily from LAMOST ($T_{\rm eff}$ and reddening), \textit{Kepler} and APOGEE ($\log g$), and APOGEE ($[\mathrm{Fe/H}]$, $[\alpha/\mathrm{Fe}]$, $[\mathrm{C/Fe}]$, and $[\mathrm{N/Fe}]$).

After cross-matching and applying quality cuts, only one of the 89,762 stars in the original temperature training sample has $T_{\rm eff}<3500$~K. To improve the coverage of the cool-star regime across a broad range of surface gravities, we supplement the original sample with M dwarfs and M giants from the LAMOST DR13 low-resolution M-star catalog~\citep[see][]{SCDu24}.We adopt $T_{\rm eff}$ and $\log g$ from the LAMOST M-star catalog for all supplementary M stars, including those already present in the original training sample. The expanded training sample contains 128,304 stars with $T_{\rm eff}<3500$~K.

To homogenize the metallicity labels, we assess the difference between the LAMOST and APOGEE metallicity scales using 683 M giants in the training sample with reliable APOGEE DR17 abundance measurements~\citep{SCAbo22}. The LAMOST $[\mathrm{M/H}]$ estimates are systematically higher than the APOGEE $[\mathrm{Fe/H}]$ measurements, with a mean offset of 0.305~dex and a standard deviation of 0.215~dex. We therefore subtract this mean offset from the metallicity labels of the supplementary M giants used for training and validation. No such correction is applied to the M-dwarf labels, as the LAMOST and APOGEE metallicity scales are in good agreement for these stars. The test-set measurements and model predictions are also left uncorrected. We note that the metallicity labels for M stars include both $[\mathrm{Fe/H}]$ and $[\mathrm{M/H}]$ measurements. However, most of these stars are nearby dwarfs with little or no $\alpha$-enhancement, for which $[\mathrm{M/H}]\simeq[\mathrm{Fe/H}]$ is a reasonable approximation.

To extend the reddening training sample to cool dwarfs, we adopt the $E(G_{\rm BP}-G_{\rm RP})$ estimates of \citet{SCShen22}, derived by combining LAMOST DR8 spectra with Gaia EDR3 photometry. We require an $i$-band signal-to-noise ratio (S/N) of at least 20 and a reddening uncertainty of $0<\sigma_{E (G_{\rm BP} - G_{\rm RP})}\leq0.08$~mag. Among the 237,698 selected M dwarfs, 4,534 already have reddening labels in the original training sample, which we retain. For the remaining 233,164 stars, we adopt the published reddening estimates, including negative values to avoid introducing biases at low reddening.

For the asteroseismic model, we assemble a separate training sample of 16,047 \textit{Kepler} red giants with measurements of stellar masses, radii, $\nu_{\max}$, and $\Delta\nu$ from \citet{SCYu18}. Dipole-mode period spacings are also included where available~\citep{SCStello13,SCVrard16}.

\subsection{Validation Samples}\label{sec:comparison_data}

Table~\ref{tab:validation_samples} summarizes the samples used to validate the SpecCLIP estimates and calibrate their uncertainties. Sample selection is performed separately for each parameter to maximize the number of stars available for individual comparisons.

\paragraph{External reference catalogs.}

We adopt $T_{\rm eff}$, $\log g$, $[\mathrm{Fe/H}]$, $[\mathrm{C/Fe}]$, and $[\mathrm{N/Fe}]$ from GALAH DR4~\citep{2025PASA...42...51B}, and $[\alpha/\mathrm{Fe}]$ from GALAH DR3~\citep{2021MNRAS.506..150B}. The LAMOST DR9 DD-Payne catalog~\citep{2025ApJS..279....5Z,ZhangXiang2025DR9DDPayne} provides an additional reference sample for validating atmospheric parameters and nitrogen abundances.

To assess the reliability of the carbon abundance estimates in the metal-poor regime, we further use the measurements of Jiang et al.~(in preparation), derived from BOSS DR20 spectra~\citep[for the spectrographs, see][]{2013AJ....146...32S}. We also adopt photometric metallicities from Pristine DR1~\citep{2024A&A...692A.115M}, derived from narrow-band photometry covering the Ca\,\textsc{ii} H and K lines, to validate the SpecCLIP metallicity estimates at low metallicities.

\paragraph{Galactic star clusters.}

We use the Galactic star cluster and associated membership catalogs of \citet[][hereafter H24]{2024A&A...686A..42H}, including both open clusters (OCs) and globular clusters (GCs). The approximately homogeneous metallicities of cluster members provide an important test of the internal consistency of the SpecCLIP estimates across different evolutionary stages. We select cluster members with membership probabilities $\texttt{Prob}>0.5$, $0<\texttt{RUWE}<1.4$, and \texttt{xp\_snr\_mean} of XP spectra (as defined in Section~\ref{sec:xp_models}) greater than 60.

For OCs, we adopt reference metallicities from \citet[][hereafter N16]{2016A&A...585A.150N} and derive additional cluster metallicities from LAMOST DR13 spectra~\citep{LAMOSTDR13LRS}. For GCs, we use metallicities from the 2010 edition of the Harris catalog~\citep[][hereafter H10]{1996AJ....112.1487H,2010arXiv1012.3224H} and the high-resolution UVES measurements of \citet[][hereafter C09]{2009A&A...508..695C}. These reference samples collectively comprise 174 distinct OCs and 76 GCs. We also adopt the extinction estimates from H24 to validate the mean reddening estimates of OC members.

\paragraph{Wide binary systems.}

Wide binaries provide complementary tests of the internal consistency of the inferred stellar parameters, as their components are generally expected to share a common initial chemical composition and experience similar foreground extinction. We select wide binaries from the catalog of \citet{2021MNRAS.506.2269E}, requiring projected separations below 10,000~au and $0<\texttt{RUWE}\leq1.4$ for both components. We distinguish giant--dwarf and dwarf--dwarf pairs using extinction-corrected colors and absolute magnitudes.

\paragraph{Comparison with Gaia DR4 GSP-Phot.}

To benchmark the performance of SpecCLIP against Gaia DR4 GSP-Phot~\citep{SCGaiaDR4,Creevey2026DR4AP}, we apply the same external and internal validation tests to the GSP-Phot estimates. Common sources are identified by their Gaia DR4 \texttt{source\_id} in the \href{https://gea.esac.esa.int/archive/documentation/GDR4/Gaia_archive/chap_datamodel/sec_dm_astrophysical_parameters/ssec_dm_ap_xp.html}{\texttt{gaiadr4.ap\_xp}} table. For metallicity, we adopt the \texttt{feh\_gspphot} estimates.

Direct comparisons between SpecCLIP and GSP-Phot are restricted to stars with valid measurements of the parameter under consideration in both catalogs and GALAH DR4. For the wide-binary tests, we restrict the analysis to pairs common to both catalogs. Requiring valid metallicity estimates for both binary components in both catalogs slightly reduces the dwarf--dwarf sample (Table~\ref{tab:validation_samples}).

\paragraph{Uncertainty calibration.}

For the empirical uncertainty calibration, we extend the spectroscopic comparison samples to include stars with mean XP spectral S/N greater than 0 and require positive reported uncertainties for the reference measurements. For the reddening uncertainty calibration, we select main-sequence binary pairs with a chance-alignment probability below 0.01. Both components are required to have positive XP spectral S/N values that differ by a factor of less than 1.2. The division of the samples into calibration and independent validation sky regions is described in Appendix~\ref{sec:xp_uncertainty}.

\begin{table*}[!htbp]
\centering
\caption{Comparison samples and uncertainty calibration samples for the SpecCLIP Gaia~DR4 XP catalog.}
\label{tab:validation_samples}
\begingroup
\footnotesize
\setlength{\tabcolsep}{2pt}
\renewcommand{\arraystretch}{1.05}
\noindent
\par\noindent
\makebox[\linewidth][c]{%
\resizebox{\linewidth}{!}{%
\begin{tabular}{@{}lllrc@{}}
\hline
Reference data & Quantity or sample & Main selection & Sample size & Ref. \\
\hline
\multicolumn{5}{@{}l}{\textit{Individual stars}}\\
GALAH DR4 & $T_{\rm eff}$ and $\log g$ & \texttt{xp\_snr\_mean}$>15$, mean CCD S/N $>20$ & 686,014 & 1 \\
GALAH DR4 & [Fe/H] & \texttt{xp\_snr\_mean}$>15$, [Fe/H] flag $=0$ & 527,528 & 1 \\
GALAH DR3 & [$\alpha$/Fe] & \texttt{xp\_snr\_mean}$>15$, [$\alpha$/Fe] flag $=0$ & 400,970 & 2 \\
GALAH DR4 & [C/Fe] & \texttt{xp\_snr\_mean}$>15$, [C/Fe] flag $=0$ & 219,478 & 1 \\
GALAH DR4 & [N/Fe] & \texttt{xp\_snr\_mean}$>15$, [N/Fe] flag $=0$ & 178,182 & 1 \\
LAMOST DR9 DD-Payne & $T_{\rm eff}$, $\log g$, and [Fe/H] & \texttt{xp\_snr\_mean}$>15$, $g$-band S/N $>30$ & 1,761,457 & 3, 4 \\
LAMOST DR9 DD-Payne & [N/Fe] & \texttt{xp\_snr\_mean}$>15$, [N/Fe] flag $=0$ & 2,214,226 & 3, 4 \\
Jiang et al. in prep & [C/Fe] & \texttt{xp\_snr\_mean}$>15$, one closed profile interval & 28,470 & 5 \\
PRISTINE DR1 & [Fe/H] & \texttt{xp\_snr\_mean}$>60$, [Fe/H] $<-1$ in both catalogs & 43,449 & 6 \\[2pt]
\multicolumn{5}{@{}l}{\textit{Galactic clusters}}\\
N16 & Open clusters, [Fe/H] & \texttt{xp\_snr\_mean}$>60$, high-quality spectroscopy & 81 & 7, 8 \\
LAMOST DR13 & Open clusters, [Fe/H] & \texttt{xp\_snr\_mean}$>60$, $g$-band S/N $>50$ & 115 & 7, 9 \\
H10 & Globular clusters, [Fe/H] & \texttt{xp\_snr\_mean}$>60$ & 76 & 7, 10, 11 \\
C09 & Globular clusters, [Fe/H] & \texttt{xp\_snr\_mean}$>60$, UVES measurements & 18 & 7, 12 \\
H24 & Open clusters, $E(BP-RP)$ & \texttt{xp\_snr\_mean}$>60$, ordered $A_V$ percentiles & 3,912 & 7 \\[2pt]
\multicolumn{5}{@{}l}{\textit{Wide binaries (pairs)}}\\
El-Badry et al. & Giant--dwarf & \texttt{xp\_snr\_mean}$_{\min}>15$, 30, 60 & 5,617 / 3,559 / 1,967 & 13 \\
El-Badry et al. & Dwarf--dwarf & \texttt{xp\_snr\_mean}$_{\min}>15$, 30, 60 & 125,409 / 65,260 / 26,146 & 13 \\[2pt]
\multicolumn{5}{@{}l}{\textit{Samples common to SpecCLIP and Gaia DR4 GSP-Phot}}\\
GALAH DR4 & $T_{\rm eff}$ and $\log g$ & \texttt{xp\_snr\_mean}$>15$, all three catalogs & 685,831 & 1, 14 \\
GALAH DR4 & [Fe/H] & \texttt{xp\_snr\_mean}$>15$, all three catalogs & 527,347 & 1, 14 \\
El-Badry et al. & Dwarf--dwarf pairs, [Fe/H] & \texttt{xp\_snr\_mean}$_{\min}>15$, 30, 60 & 125,385 / 65,239 / 26,134 & 13, 14 \\[2pt]
\multicolumn{5}{@{}l}{\textit{Empirical uncertainty samples, including the held-out sky regions}}\\
LAMOST DR9 DD-Payne & $T_{\rm eff}$, $\log g$, and [Fe/H] & \texttt{xp\_snr\_mean}$>0$, $g$-band S/N $>30$ & 1,774,647 & 3, 4 \\
GALAH DR3 & [$\alpha$/Fe] & \texttt{xp\_snr\_mean}$>0$, mean CCD S/N $>30$ & 232,580 & 2 \\
Jiang et al. in prep & [C/Fe] & \texttt{xp\_snr\_mean}$>0$, XP [Fe/H] $<-0.5$ & 28,219 & 5 \\
GALAH DR4 & [C/Fe] &
\shortstack[l]{\texttt{xp\_snr\_mean}$>0$, XP [Fe/H] $\geq-0.5$,\\
CCD S/N $>50$}
& 103,228 & 1 \\
El-Badry et al. & $E(BP-RP)$ &
\shortstack[l]{Main-sequence pairs,\\
\texttt{xp\_snr\_mean}$_{\max}$/\texttt{xp\_snr\_mean}$_{\min}<1.2$}
& 50,242 pairs & 13 \\
\hline
\end{tabular}%
}%
}
\par
\endgroup
\par\tablecomments{Counts refer to stars unless clusters or pairs are indicated. They precede residual clipping or uncertainty binning. The samples overlap. Cluster means require at least 11 retained XP members. For binaries, \texttt{xp\_snr\_mean}$_{\min}$ and \texttt{xp\_snr\_mean}$_{\max}$ denote the lower and higher component values of \texttt{xp\_snr\_mean}. The three counts correspond to the three nested cuts in order. Requiring measurements in both XP catalogs reduces only the dwarf--dwarf [Fe/H] sample.}
\par\tablerefs{(1)~\citet{2025PASA...42...51B},
(2)~\citet{2021MNRAS.506..150B},
(3)~\citet{2025ApJS..279....5Z},
(4)~\citet{ZhangXiang2025DR9DDPayne},
(5)~\citet{2013AJ....146...32S} (BOSS spectrographs),
(6)~\citet{2024A&A...692A.115M},
(7)~\citet{2024A&A...686A..42H},
(8)~\citet{2016A&A...585A.150N},
(9)~\citet{LAMOSTDR13LRS},
(10)~\citet{1996AJ....112.1487H},
(11)~\citet{2010arXiv1012.3224H},
(12)~\citet{2009A&A...508..695C},
(13)~\citet{2021MNRAS.506.2269E},
(14)~\citet{Creevey2026DR4AP}.}
\end{table*}

\section{Application of SpecCLIP to Gaia DR4}\label{sec:xp_models}

\textit{Gaia} DR4 replaced the DR3 Hermite basis with cubic B-splines \citep{SCDeAngeli23,SCDeAngeli26}. We reconstructed mean XP spectra at 2~nm intervals over 336--1020~nm with GaiaXPy v3.0.0 \citep{SCMontegriffo26,SCGaiaXPy30}. Before normalizing at 550~nm, we averaged the median S/N in the 400--630 and 650--900~nm bands to obtain \texttt{xp\_snr\_mean}. These intervals are chosen to exclude the BP/RP transition region and the regions of very low S/N near the spectral edges.

Relative to LAMOST DR13, owing to changes in the XP spectral shapes induced by the updated basis functions, the original SpecCLIP model \citep{SCZhao26} gave larger stellar parameter scatter for DR4 than for DR3 spectra of the same stars. To adapt SpecCLIP to DR4, we froze the XP encoder and
projection network of the pretrained \mbox{CLIP-pr} model.
We used the resulting 768-dimensional projected XP
embeddings for all seven labels and retrained only the
downstream multilayer perceptrons (MLPs) on the reference
samples described in Section~\ref{sec:scdata}. For $T_{\rm eff}$, $\log g$, [Fe/H], [$\alpha$/Fe], [C/Fe], [N/Fe], and $E(G_{\rm BP}-G_{\rm RP})$, we took the median of three MLP predictions per label.

We selected 32,741,294 giant candidates based on $(G_{\rm BP}-G_{\rm RP})_0$ and $\log g$, and inferred three asteroseismic quantities, as well as stellar masses and radii, from their XP spectra (Appendices~\ref{app:rc_selection} and~\ref{app:vac_columns}). Based on the inferred asteroseismic parameters, distance can be further estimates for 1,650,787 red clump candidates.

\section{Validation of the SpecCLIP parameter catalog}\label{sec:compare}

We assess the reliability of the SpecCLIP estimates through comparisons with spectroscopic measurements of individual stars, reference metallicities and reddenings of Galactic star clusters, and photometric metallicities from Pristine. Wide binary systems provide complementary tests of the internal consistency of the inferred $[\mathrm{Fe/H}]$ and $E(G_{\rm BP}-G_{\rm RP})$. For the GALAH and wide-binary samples, we perform the same tests on the Gaia DR4 GSP-Phot estimates for direct comparison with SpecCLIP.

The validation samples are summarized in Table~\ref{tab:validation_samples}. We require \texttt{xp\_snr\_mean}$>15$ for the spectroscopic comparisons and \texttt{xp\_snr\_mean}$>60$ for the cluster and Pristine samples. For wide binaries, both components must satisfy the adopted \texttt{xp\_snr\_mean} threshold. Stars included in the original training or test sets during model development are excluded from the samples used for external validation.

For comparisons involving individual stars, we define the residual as $\Delta X=X_{\rm XP}-X_{\rm ref}$. We iteratively reject stars with residuals deviating by more than $3\sigma$ from the mean until convergence, and report the mean offset ($\mu$) and standard deviation ($\sigma$) of the retained residuals. For visualization purposes, each panel in Figures~\ref{fig:xp_galah}--\ref{fig:xp_ddpayne} shows 50,000 stars randomly drawn from the corresponding sample before clipping, whereas the reported statistics are calculated using the full sample after clipping.

\subsection{Comparison with GALAH}\label{sec:galah_compare}

We adopt $T_{\rm eff}$, $\log g$, [Fe/H], [C/Fe], and [N/Fe] from GALAH DR4 \citep{2025PASA...42...51B} and [$\alpha$/Fe] from GALAH DR3 \citep{2021MNRAS.506..150B}. We require a mean signal-to-noise ratio greater than 20 across the four GALAH DR4 CCDs and $0<\texttt{ruwe}\leq1.4$. For stars observed more than once, we retain the spectrum with the highest mean signal-to-noise ratio. For each abundance comparison, we require the corresponding GALAH abundance flag to be zero.

The first row of Figure~\ref{fig:xp_galah}(a) and Figure~\ref{fig:xp_galah}(b) compare the atmospheric parameters derived from SpecCLIP and \textit{Gaia} DR4 GSP-Phot, respectively, with those from GALAH DR4. For the 686,014 stars with valid $T_{\rm eff}$ and $\log g$ estimates from both SpecCLIP and GALAH DR4, the mean offsets are $+24.8$~K and $-0.031$~dex, with scatters of 116.1~K and 0.138~dex, respectively. For the 527,528 stars with valid [Fe/H] estimates, we find a negligible mean offset of $+0.003$~dex and a scatter of 0.073~dex.

To ensure a direct comparison between SpecCLIP and GSP-Phot, we restrict each atmospheric-parameter sample to stars with valid estimates in all three catalogs, yielding 685,831 stars for $T_{\rm eff}$ and $\log g$ and 527,347 stars for [Fe/H]. The mean GSP-Phot offsets relative to GALAH are $+103.2$~K, $+0.017$~dex, and $+0.102$~dex, respectively. SpecCLIP and GSP-Phot achieve comparable scatters in $T_{\rm eff}$ (116.0 versus 114.2~K), but SpecCLIP exhibits a substantially smaller systematic offset. The improvement in metallicity is particularly pronounced: SpecCLIP reduces the scatter by nearly a factor of two (0.073 versus 0.144~dex), with a negligible systematic offset relative to GALAH. At the metal-poor end, the difference in performance is even more pronounced, with GSP-Phot systematically overestimating [Fe/H] by more than 0.3~dex and exhibiting a substantially larger scatter than SpecCLIP.

In contrast, GSP-Phot yields a smaller scatter in $\log g$ than SpecCLIP (0.079 versus 0.138~dex). This difference likely reflects the additional constraints from parallaxes, apparent $G$ magnitudes, and stellar evolution models incorporated into GSP-Phot~\citep{2023A&A...674A..27A,Creevey2026DR4AP}, whereas the SpecCLIP estimates presented here are derived solely from XP spectra.  Indeed, by incorporating \textit{Gaia} DR4 parallaxes and stellar evolution models, Feng et al.~(2026, submitted) further improve the SpecCLIP-based surface gravity estimates, achieving a scatter of 0.068~dex relative to GALAH, even smaller than that of GSP-Phot.

The comparison with GALAH also allows us to assess the reliability of the chemical abundance ratios inferred by SpecCLIP. The second row of Figure~\ref{fig:xp_galah}(a) presents these comparisons for 400,970 stars in [$\alpha$/Fe], 219,478 stars in [C/Fe], and 178,182 stars in [N/Fe]. The SpecCLIP [$\alpha$/Fe] and [C/Fe] estimates exhibit small systematic offsets of $-0.020$ and $-0.024$~dex and scatters of 0.066 and 0.083~dex, respectively. In contrast, the SpecCLIP [N/Fe] estimates span a narrower abundance range than those from GALAH, with a mean offset of $+0.121$~dex and a scatter of 0.138~dex, indicating limitations in the nitrogen abundance estimates from XP spectra.

\subsection{Comparison with LAMOST DR9 DD-Payne and BOSS}\label{sec:dr9_boss_compare}

We use LAMOST DR9 DD-Payne to obtain another comparison for the atmospheric parameters and [N/Fe]. We select unique spectra (\texttt{UNIQFLAG}$=1$) with a $g$-band signal-to-noise ratio greater than 30 and valid values of both \texttt{FLAGCHISQ} flags, each at most 3. For the atmospheric parameters, we require $0<\texttt{ruwe}\leq1.4$ for the XP source and a valid DD-Payne surface gravity with a positive reported uncertainty. For nitrogen, we require \texttt{FLAG\_N\_FE}$=0$ and a finite abundance with a positive reported uncertainty.

\begin{figure*}[!t]
\centering
\begin{minipage}[c]{.535\linewidth}
\centering
\includegraphics[width=\linewidth]{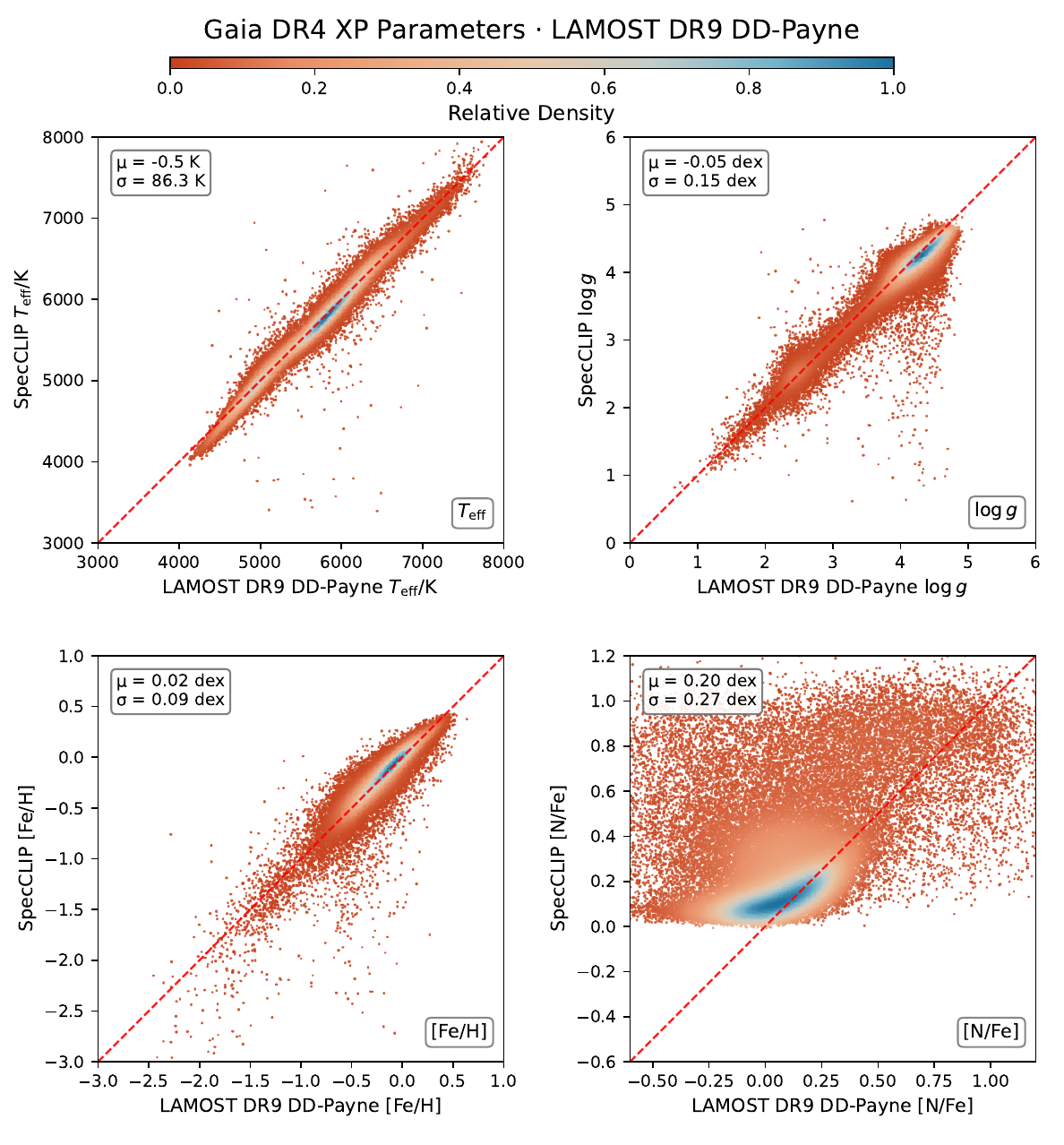}
\caption{SpecCLIP versus LAMOST DR9 DD-Payne for $T_{\rm eff}$ and $\log g$ (top) and [Fe/H] and [N/Fe] (bottom). Colors, dashed lines, and sampling follow Figure~\ref{fig:xp_galah}. The annotations give the clipped mean and scatter of SpecCLIP minus DD-Payne.}
\label{fig:xp_ddpayne}
\end{minipage}\hfill%
\begin{minipage}[c]{.435\linewidth}
\centering
\includegraphics[width=\linewidth]{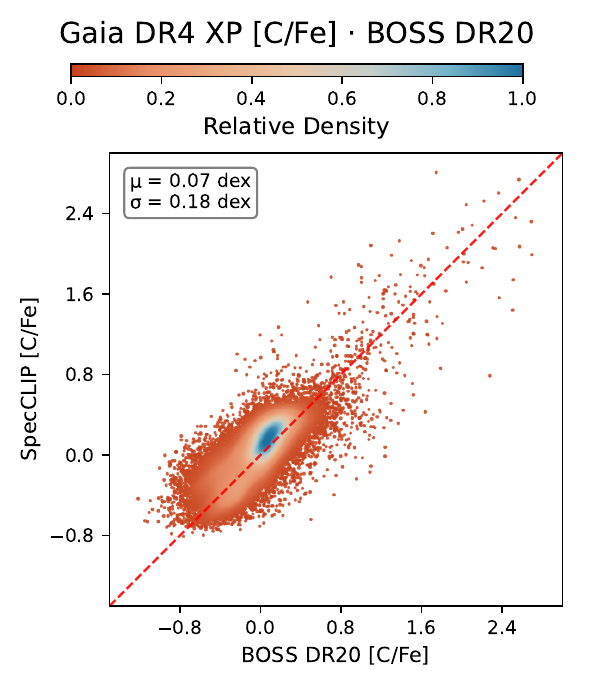}
\caption{Comparison of [C/Fe] from SpecCLIP and BOSS. The red dashed line denotes equality. The color scale shows the relative stellar density for all 28,470 stars. The labels give the clipped mean and scatter of the SpecCLIP minus BOSS differences for the full sample.}
\label{fig:xp_boss_cfe}
\end{minipage}
\end{figure*}

Figure~\ref{fig:xp_ddpayne} shows the results for 1,761,457 stars with atmospheric parameters and 2,214,226 stars with nitrogen abundances. The mean offsets in $T_{\rm eff}$, $\log g$, and [Fe/H] are $-0.5$~K, $-0.048$~dex, and $+0.019$~dex, with corresponding scatters of 86.3~K, 0.147~dex, and 0.087~dex. The positive [N/Fe] offset found with GALAH is also present in this comparison. The SpecCLIP [N/Fe] estimates exceed the DD-Payne values by 0.199~dex on average, with a scatter of 0.267~dex.

To assess the reliability of the $[\mathrm{C/Fe}]$ estimates at lower metallicities, we use the carbon abundance (Jiang et al. in prep) measurements with a finite point estimate and a single closed profile interval. For the 28,470 stars in common, the mean offset between SpecCLIP and BOSS DR20 is $+0.073$~dex, with a scatter of 0.179~dex (Figure~\ref{fig:xp_boss_cfe}). Although this scatter is approximately twice that obtained for the GALAH sample, the two comparisons probe substantially different abundance regimes. The GALAH sample predominantly covers a narrow range of $[\mathrm{C/Fe}]\simeq-0.3$ to $+0.2$~dex, whereas the BOSS DR20 sample spans a much broader range of $[\mathrm{C/Fe}]\simeq-1.22$ to $+2.68$~dex and extends to considerably lower metallicities. The latter thus provides a more stringent test of the SpecCLIP carbon abundance estimates, particularly in the carbon-enhanced metal-poor regime.

\subsection{Validation Using Galactic Clusters}\label{sec:clusterFEH-test}

We adopt the membership assignments of \citet[][hereafter H24]{2024A&A...686A..42H} and retain only open and globular clusters (i.e. types \texttt{o} and \texttt{g} in H24). We require a membership probability greater than 0.5, $0<\texttt{RUWE}<1.4$ in the H24 member catalog, and \texttt{xp\_snr\_mean}$>60$. After excluding known model-development stars, we obtain 180,847 membership records for 180,776 distinct stars in 5,522 open clusters and 118 globular clusters.

For each cluster, we calculate the mean and sample standard deviation of the member measurements separately for [Fe/H] and $E(BP-RP)$. We iteratively reject measurements more than three standard deviations from the mean for up to ten iterations. We retain a cluster for a given quantity if at least 11 members remain. Each cluster then contributes one point to the comparison, and we apply the residual clipping described above to the distribution of cluster differences.

For open clusters, we use the high-quality spectroscopic metallicities compiled by \citet[][hereafter N16]{2016A&A...585A.150N}  and mean metallicities derived from LAMOST DR13. We require at least one contributing high-quality spectrum in N16. For LAMOST, we select H24 members with valid [Fe/H] and a $g$-band signal-to-noise ratio greater than 50, retaining the highest signal-to-noise observation of each star. We calculate the LAMOST means independently of the XP means using the same clipping and minimum membership criteria.

\begin{figure*}[!t]
\centering
\begin{minipage}[c]{.534\linewidth}
\centering
\includegraphics[width=\linewidth]{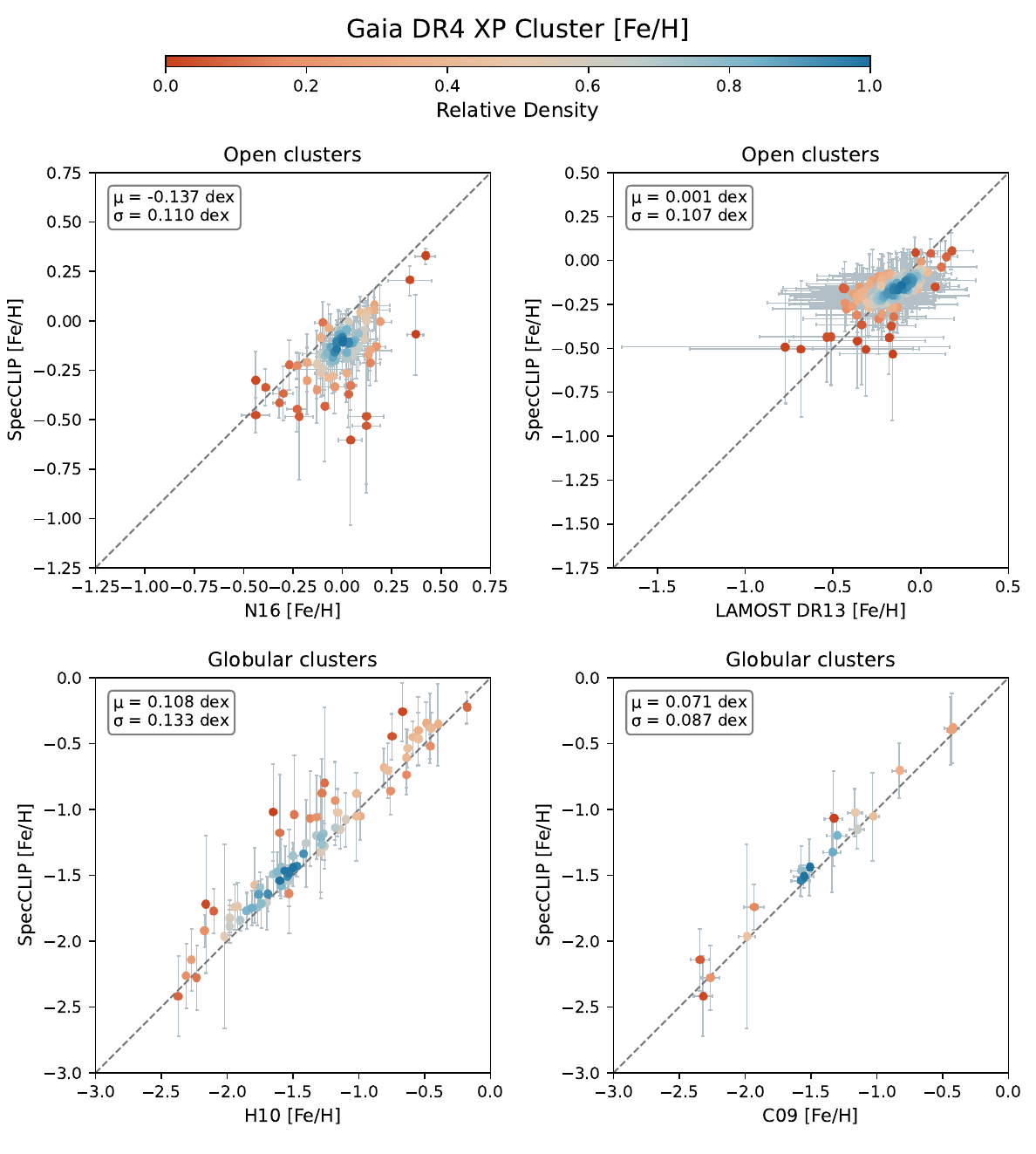}
\caption{Mean cluster metallicities from SpecCLIP compared with N16 and LAMOST DR13 for open clusters (upper left and upper right) and with H10 and C09 for globular clusters (lower left and lower right). Each point represents one cluster. Color indicates the relative density of points. The vertical bars show the dispersion among XP members. Horizontal bars give the N16 uncertainties, the LAMOST member dispersions, or the C09 statistical and systematic uncertainties added in quadrature. H10 provides no individual cluster metallicity errors. The dashed lines denote equality. The labels give the clipped mean and scatter of the XP minus reference cluster metallicities.}
\label{fig:cluster_feh}
\end{minipage}\hfill%
\begin{minipage}[c]{.436\linewidth}
\centering
\includegraphics[width=\linewidth]{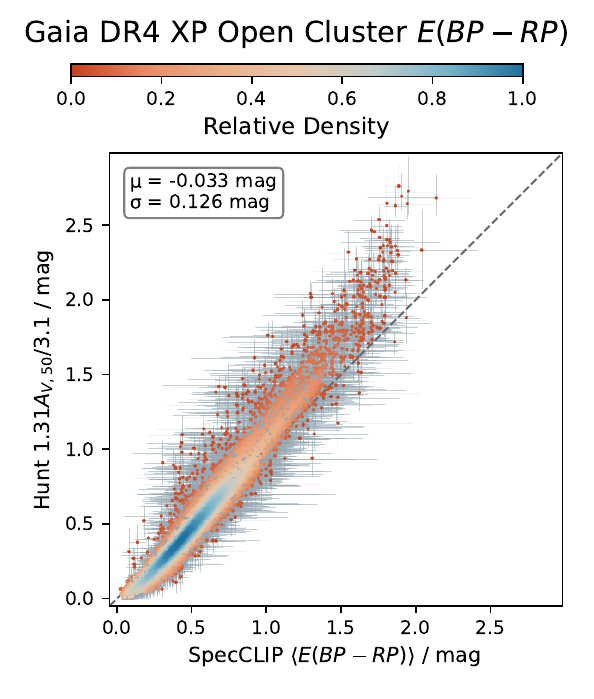}
\caption{Comparison of the mean SpecCLIP $E(BP-RP)$ of cluster members with the H24 median extinction converted to $E(BP-RP)$. Each point represents one of the 3,912 open clusters. Horizontal bars show the dispersion among XP members. Vertical bars span the converted 16th to 84th percentiles of $A_V$. The dashed line indicates equality. The labels give the mean and scatter of $\Delta E(BP-RP)$ from Equation~\eqref{eq:h24_ebr} after iterative $3\sigma$ clipping.}
\label{fig:cluster_ebr}
\end{minipage}
\end{figure*}

The upper panels of Figure~\ref{fig:cluster_feh} show 81 open clusters in common with N16 and 115 with LAMOST DR13. After clipping, 78 and 114 clusters enter the respective statistics. The mean offsets differ markedly, at $-0.137$~dex relative to N16 and $+0.001$~dex relative to LAMOST DR13, while the scatters are similar, at 0.110 and 0.107~dex.

For globular clusters, we adopt the 2010 edition of the Harris catalog (H10) and the UVES measurements in Table~1 of \citet[][hereafter C09]{2009A&A...508..695C}. The lower panels of Figure~\ref{fig:cluster_feh} show 76 and 18 clusters in common with H10 and C09, respectively. The mean offsets are $+0.108$ and $+0.071$~dex, with scatters of 0.133 and 0.087~dex, based on 75 and 18 clusters after clipping. The four panels together contain 174 distinct open clusters and 76 distinct globular clusters.

Adopting $R_V=3.1$ and $E(BP-RP)/E(B-V)=1.31$ for this comparison, we define
\begin{equation}
 \Delta E(BP-RP)=\langle E(BP-RP)_{\rm XP}\rangle
                   -\frac{1.31}{3.1}\,A_{V,50}.
 \label{eq:h24_ebr}
\end{equation}
Of the 3,912 open clusters in Figure~\ref{fig:cluster_ebr}, 3,738 remain after clipping. The mean residual is $-0.033$~mag, but the median is $-0.003$~mag, and the scatter is 0.126~mag.
The difference between the mean and median residuals is largely driven by the asymmetric deviations at high extinction. These deviations likely arise in part from the adoption of a fixed extinction coefficient for the Gaia $G_{\rm BP}-G_{\rm RP}$ color, as the effective extinction coefficients of these broad passbands depend on both the stellar spectral energy distribution and the amount of extinction.

Taken together, the OC and GC comparisons demonstrate the reliability of the SpecCLIP metallicity estimates across a broad metallicity range, from the relatively metal-rich disk population to the metal-poor halo population, with typical scatters of approximately 0.1~dex relative to the external reference samples. The OC reddening comparison further supports the reliability of the SpecCLIP reddening estimates, with a nearly negligible median offset of $-0.003$~mag.

\subsection{Validation in the Metal-poor Regime}\label{sec:pristine_dr4}

We select 43,449 stars in common between SpecCLIP and Pristine DR1, requiring a mean XP spectral S/N greater than 60, $0<\texttt{RUWE}\leq1.4$, and $[\mathrm{Fe/H}]<-1$ in both catalogs. Stars with Pristine metallicities of $[\mathrm{Fe/H}]\leq-4$ are excluded from the comparison.

\begin{figure*}[!t]
\centering
\includegraphics[width=\textwidth]{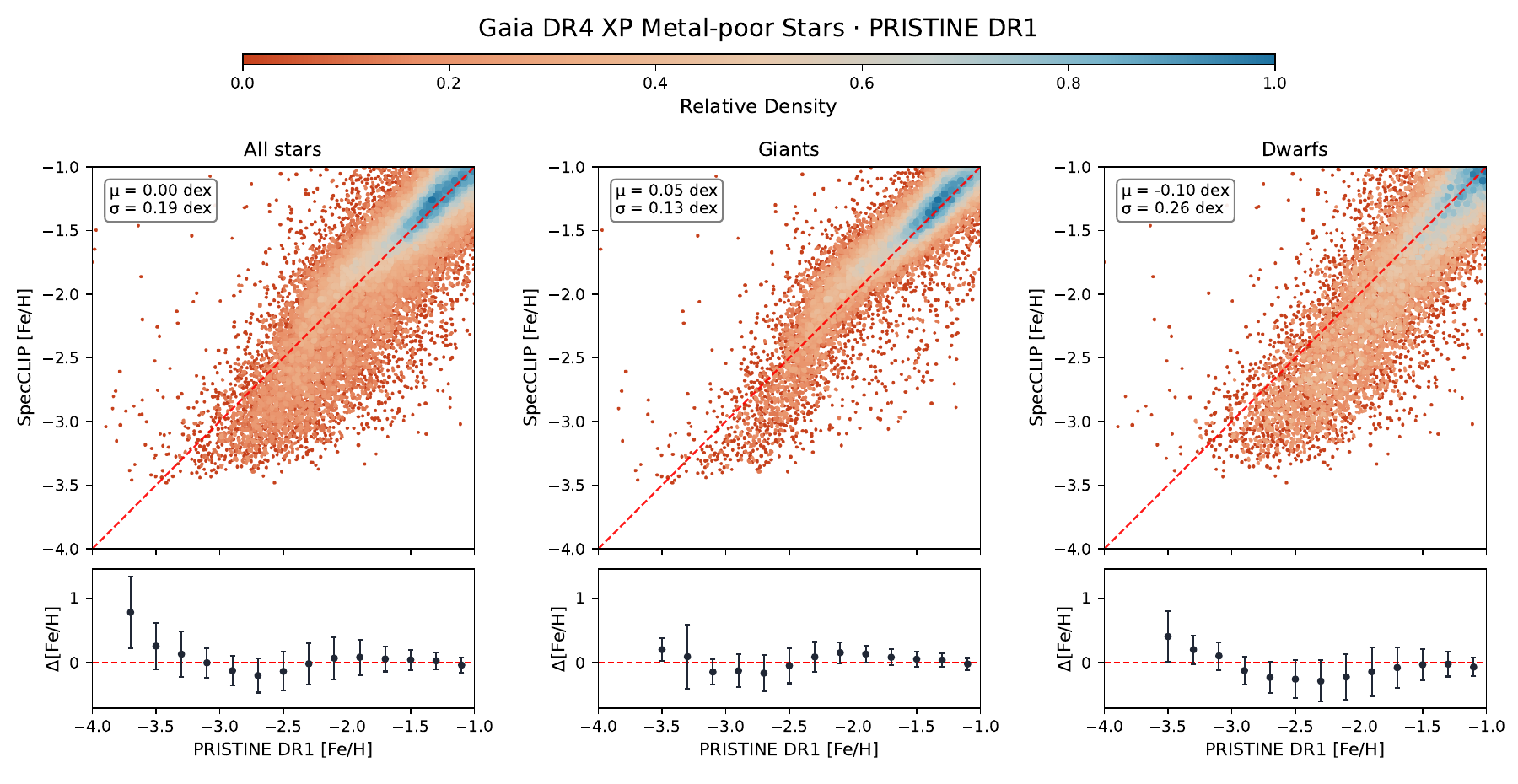}
\caption{Comparison of SpecCLIP and PRISTINE DR1
metallicities for stars with \texttt{xp\_snr\_mean}$>60$ and
$[\mathrm{Fe/H}]<-1$ in both catalogs.
From left to right, the columns show the full sample,
giants, and dwarfs, respectively.
\textit{Upper panels.} The color scale indicates the
relative stellar density, and the red dashed lines denote
equality. The annotations give the mean and standard
deviation of the SpecCLIP minus PRISTINE residuals after
iterative $3\sigma$ clipping.
\textit{Lower panels.} The points and error bars represent
the median residuals and their $1\sigma$ dispersions after
iterative $3\sigma$ clipping in 0.2~dex bins of PRISTINE
[Fe/H]. Only bins containing at least ten stars before
clipping are shown. The horizontal red dashed lines
indicate zero residual.}
\label{fig:mpstar_feh}
\end{figure*}

Figure~\ref{fig:mpstar_feh} compares the metallicity estimates from SpecCLIP and Pristine DR1. For the full sample, we find a negligible mean offset of $+0.003$~dex and a scatter of 0.185~dex. The small overall offset, however, masks systematic differences of opposite signs between giants and dwarfs. For the 26,412 giants ($\log g<3.5$), we obtain a mean offset of $+0.051$~dex and a scatter of 0.134~dex, whereas for the 17,037 dwarfs ($\log g\geq3.5$), the corresponding values are $-0.104$ and 0.257~dex, respectively. As shown in the lower panels of Figure~\ref{fig:mpstar_feh}, the median residuals for giants remain close to zero across the metallicity range probed, while dwarfs exhibit systematically negative residuals toward the metal-rich end of the sample. The scatter increases toward lower metallicities.

\subsection{Validation Using Wide Binaries}\label{sec:uwb_dr4}

The components of a wide binary are expected to have similar initial chemical compositions and nearly the same line-of-sight reddening. We use these systems to examine the consistency of the SpecCLIP measurements within a luminosity class and between giants and dwarfs.

We select pairs from \citet{2021MNRAS.506.2269E} with projected separations below 10,000~au and $0<\texttt{ruwe}\leq1.4$ for both components. We classify stars using their extinction-corrected absolute $G$ magnitudes and intrinsic colors. Giants satisfy $M_G<4$ and $(BP-RP)_0>0.8$, while dwarfs satisfy $4<M_G<12$ and $(BP-RP)_0>0.4$. For the metallicity test we also require $-3\leq[\mathrm{Fe/H}]\leq1$ for both stars.

We define $\Delta X=X_{\rm giant}-X_{\rm dwarf}$ for giant--dwarf binaries and $\Delta X=X_1-X_2$ in catalog order for dwarf--dwarf binaries. We use the lower of the two XP signal-to-noise ratios, \texttt{xp\_snr\_mean}$_{\min}=\min(\texttt{xp\_snr\_mean}_1,\texttt{xp\_snr\_mean}_2)$. The cuts \texttt{xp\_snr\_mean}$_{\min}>15$, 30, and 60 yield nested samples of 5,617, 3,559, and 1,967 giant--dwarf pairs and 125,409, 65,260, and 26,146 dwarf--dwarf pairs, respectively.

\begin{figure*}[!tp]
\centering
\begin{minipage}{.80\textwidth}
\centering
\includegraphics[width=\linewidth,trim=0bp 564bp 0bp 28bp,clip]{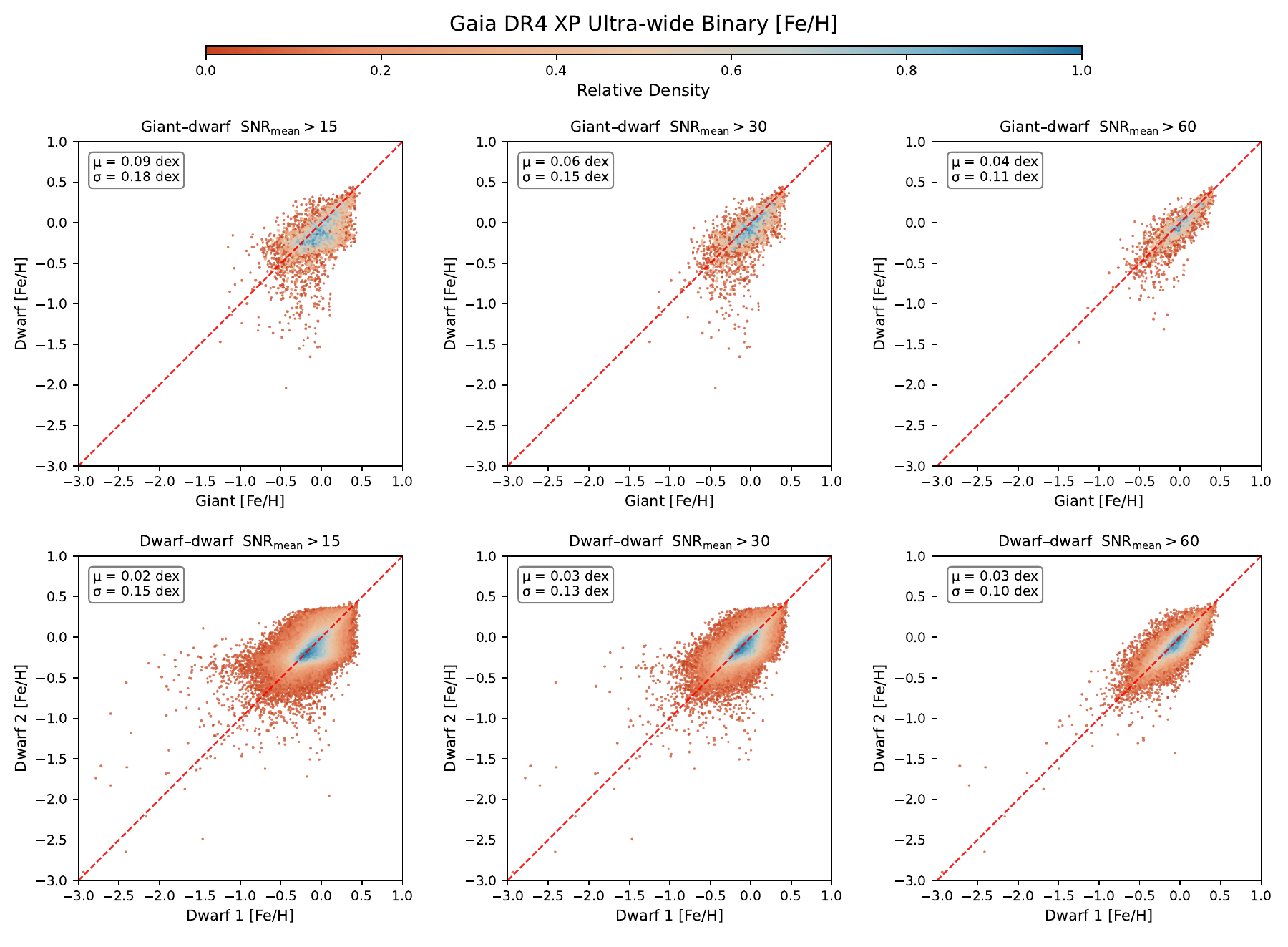}\par
{\small\bfseries (a) SpecCLIP\par}
\includegraphics[width=\linewidth,trim=0bp 6bp 0bp 72bp,clip]{uwb.pdf}\par
{\small\bfseries (b) \textit{Gaia} DR4 GSP-Phot\par}
\includegraphics[width=\linewidth,trim=0bp 6bp 0bp 70bp,clip]{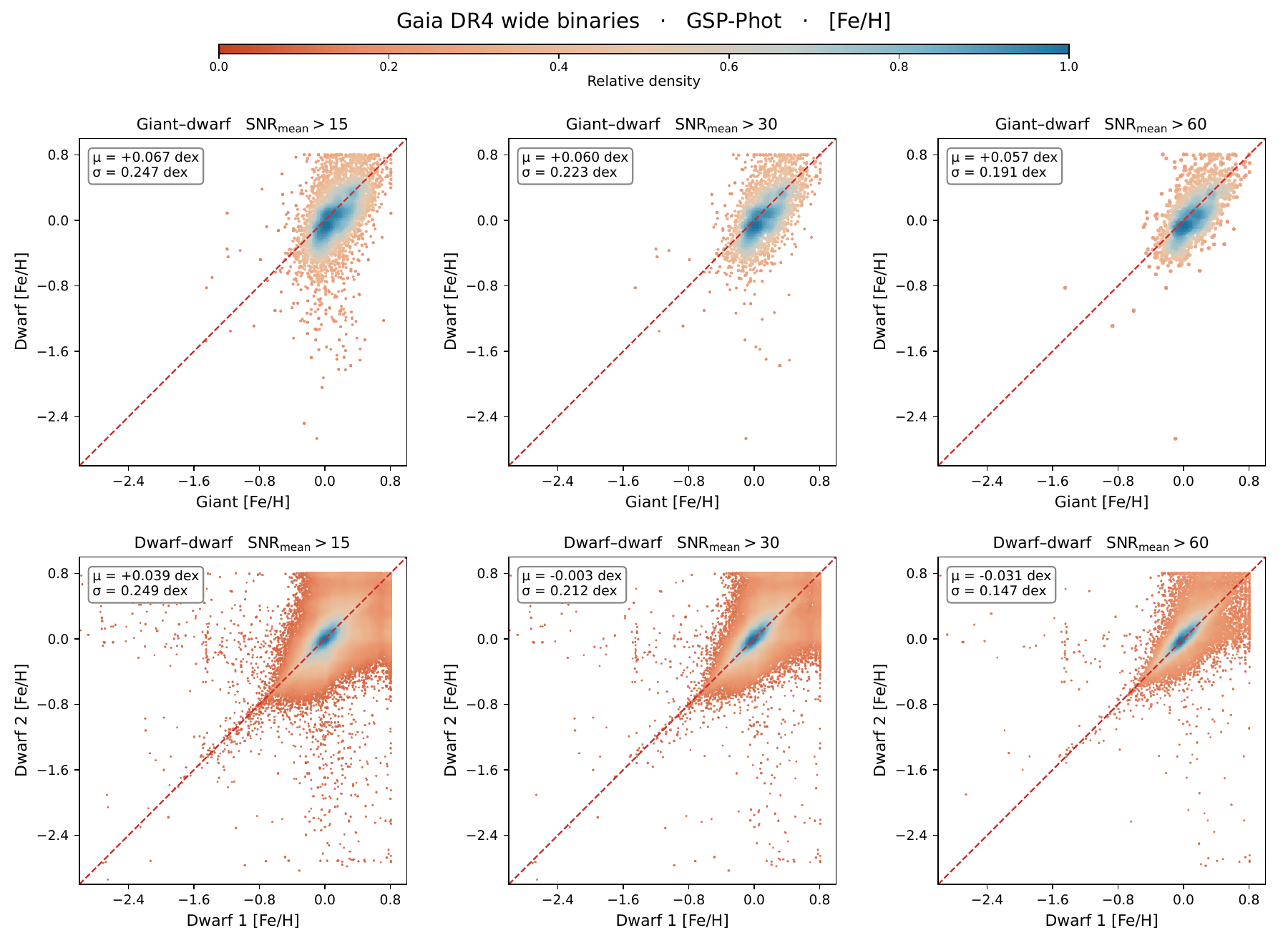}
\end{minipage}
\caption{Wide-binary [Fe/H] estimates from (a) SpecCLIP and (b) GSP-Phot. Within each block, the first row shows giant--dwarf pairs with the giant on the horizontal axis. The second row shows dwarf--dwarf pairs in catalog order. Columns require \texttt{xp\_snr\_mean}$_{\min}>15$, 30, and 60, respectively. The GSP-Phot block requires valid [Fe/H] in both catalogs. Colors indicate relative pair density and red dashed lines mark equality. Labels give the clipped mean and scatter of horizontal minus vertical values in dex.}
\label{fig:uwb}
\end{figure*}

Figure~\ref{fig:uwb} compares [Fe/H] for the two components. As the \texttt{xp\_snr\_mean}$_{\min}$ threshold increases, the mean SpecCLIP giant minus dwarf difference decreases from $+0.092$ through $+0.064$ to $+0.041$~dex. The corresponding scatters are 0.180, 0.146, and 0.112~dex. For dwarf--dwarf pairs the means are $+0.024$, $+0.030$, and $+0.026$~dex, with scatters of 0.152, 0.132, and 0.101~dex.

For the GSP-Phot comparison, we impose the metallicity limits on both components in both XP catalogs. The giant--dwarf counts are unchanged. The dwarf--dwarf counts decrease to 125,385, 65,239, and 26,134. The mean GSP-Phot giant minus dwarf differences are $+0.067$, $+0.060$, and $+0.057$~dex. From \texttt{xp\_snr\_mean}$_{\min}>15$ to \texttt{xp\_snr\_mean}$_{\min}>60$, the GSP-Phot scatter decreases from 0.247 to 0.191~dex for giant--dwarf pairs and from 0.249 to 0.147~dex for dwarf--dwarf pairs. On the same pairs with \texttt{xp\_snr\_mean}$_{\min}>60$, the SpecCLIP scatters are 0.112 and 0.101~dex, respectively.

\begin{figure*}[!tp]
\centering
\begin{minipage}{.80\textwidth}
\centering
\includegraphics[width=\linewidth,trim=0bp 564bp 0bp 28bp,clip]{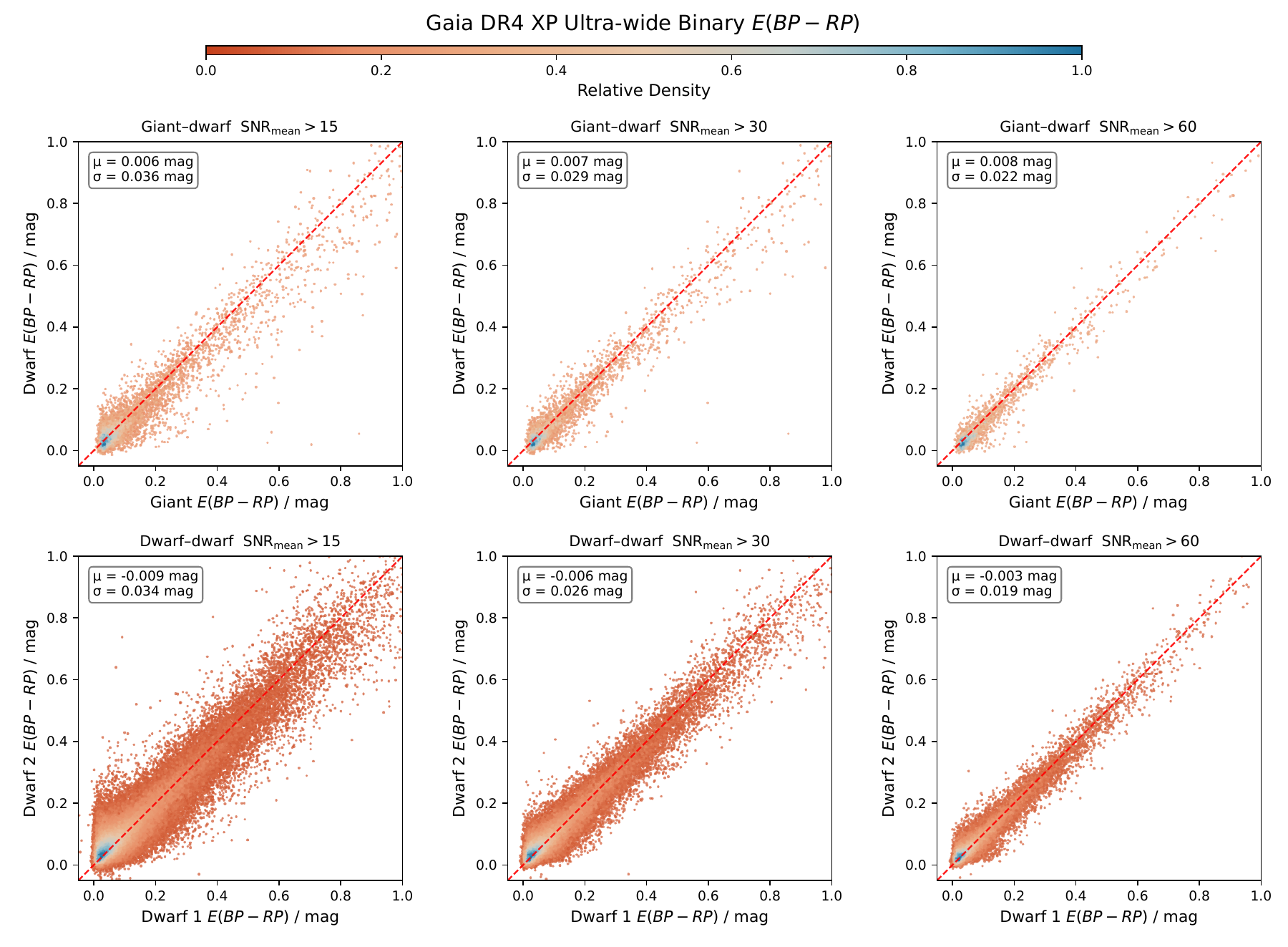}\par
{\small\bfseries (a) SpecCLIP\par}
\includegraphics[width=\linewidth,trim=0bp 6bp 0bp 72bp,clip]{uwb_ebr.pdf}\par
{\small\bfseries (b) \textit{Gaia} DR4 GSP-Phot\par}
\includegraphics[width=\linewidth,trim=0bp 6bp 0bp 70bp,clip]{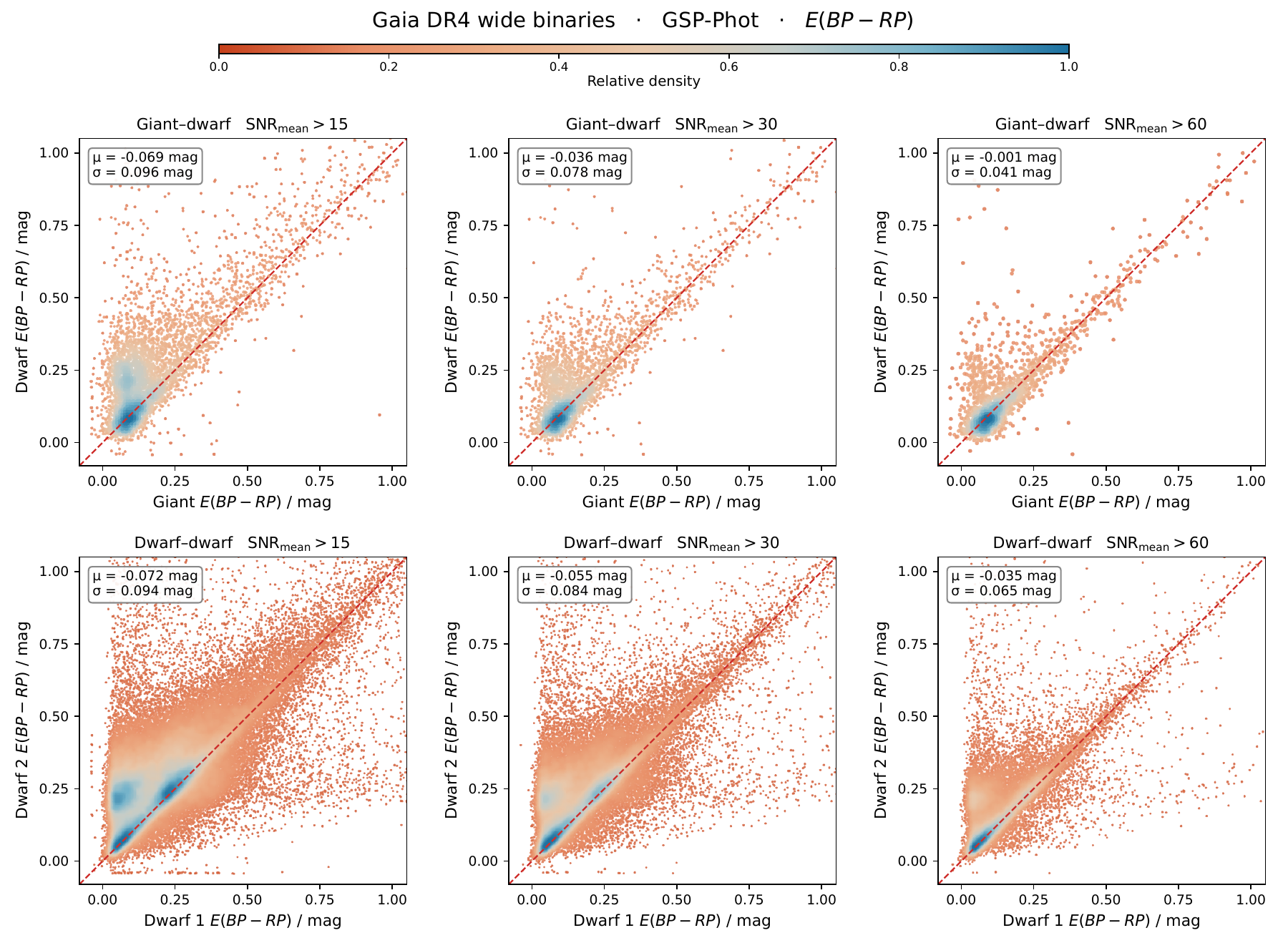}
\end{minipage}
\caption{Comparison of reddening estimates between wide-binary components from (a) SpecCLIP and (b) GSP-Phot for the same pairs. The row arrangement and S/N thresholds are identical to those in Figure~\ref{fig:uwb}. In both panels, $\mu$ and $\sigma$ denote the mean and standard deviation of the reddening differences, respectively, in units of magnitudes, after iterative $3\sigma$ clipping. The differences are calculated as giant minus dwarf (top row) and dwarf~1 minus dwarf~2 (bottom row).}
\label{fig:uwb_ebr}
\end{figure*}

Figure~\ref{fig:uwb_ebr} compares $E(BP-RP)$ for the same pairs in both catalogs. The absolute mean SpecCLIP difference is below 0.01~mag in all six subsamples. From the lowest to the highest \texttt{xp\_snr\_mean}$_{\min}$ threshold, the scatter decreases from 0.036 to 0.022~mag for giant--dwarf pairs and from 0.034 to 0.019~mag for dwarf--dwarf pairs. For the uncertainty calibration in Appendix~\ref{sec:xp_uncertainty}, we assume negligible differential reddening and independent measurement errors of comparable size for the two components.

For GSP-Phot, the mean giant minus dwarf reddening difference changes from $-0.069$ to $-0.001$~mag as the lower component S/N threshold increases from 15 to 60. The scatter of the differences decreases from 0.096 to 0.041~mag. For dwarf--dwarf pairs, the mean changes from $-0.072$ to $-0.035$~mag and the scatter decreases from 0.094 to 0.065~mag.

For both quantities, SpecCLIP yields consistently smaller component-to-component scatters than GSP-Phot for both types of binaries across all three \texttt{xp\_snr\_mean}$_{\min}$  thresholds, indicating better internal consistency. We note, however, that these tests are insensitive to systematic offsets common to both components and therefore primarily constrain the precision, rather than the absolute accuracy, of the inferred parameters.

\subsection{Parameter Uncertainties}\label{sec:catalog_errors}

We empirically calibrate the random uncertainties in $T_{\rm eff}$, $\log g$, $[\mathrm{Fe/H}]$, $[\alpha/\mathrm{Fe}]$, and $[\mathrm{C/Fe}]$ as functions of \texttt{xp\_snr\_mean} of XP spectra through comparisons with external reference catalogs, accounting for the contribution of reference measurement uncertainties to the observed residual scatters. Given the limited precision of the $[\mathrm{N/Fe}]$ estimates, we do not provide uncertainty estimates for this parameter and recommend that it be used with caution. We also caution users that the SpecCLIP metallicity estimates may be less reliable for hot stars with $T_{\rm eff}>8000$~K. Reddening uncertainties are calibrated using wide binary systems, with the catalog column \texttt{ebprp\_unc} reporting the estimated single-star reddening uncertainty at the source's own \texttt{xp\_snr\_mean}. Appendix~\ref{sec:xp_uncertainty} details the calibration procedure and coefficients.

\section{Scientific Applications of the SpecCLIP VAC}\label{sec:additional_applications}

\subsection{Stellar Populations in the Milky Way}\label{sec:xp_populations}

\begin{figure*}[!t]
\centering
\includegraphics[width=\textwidth]{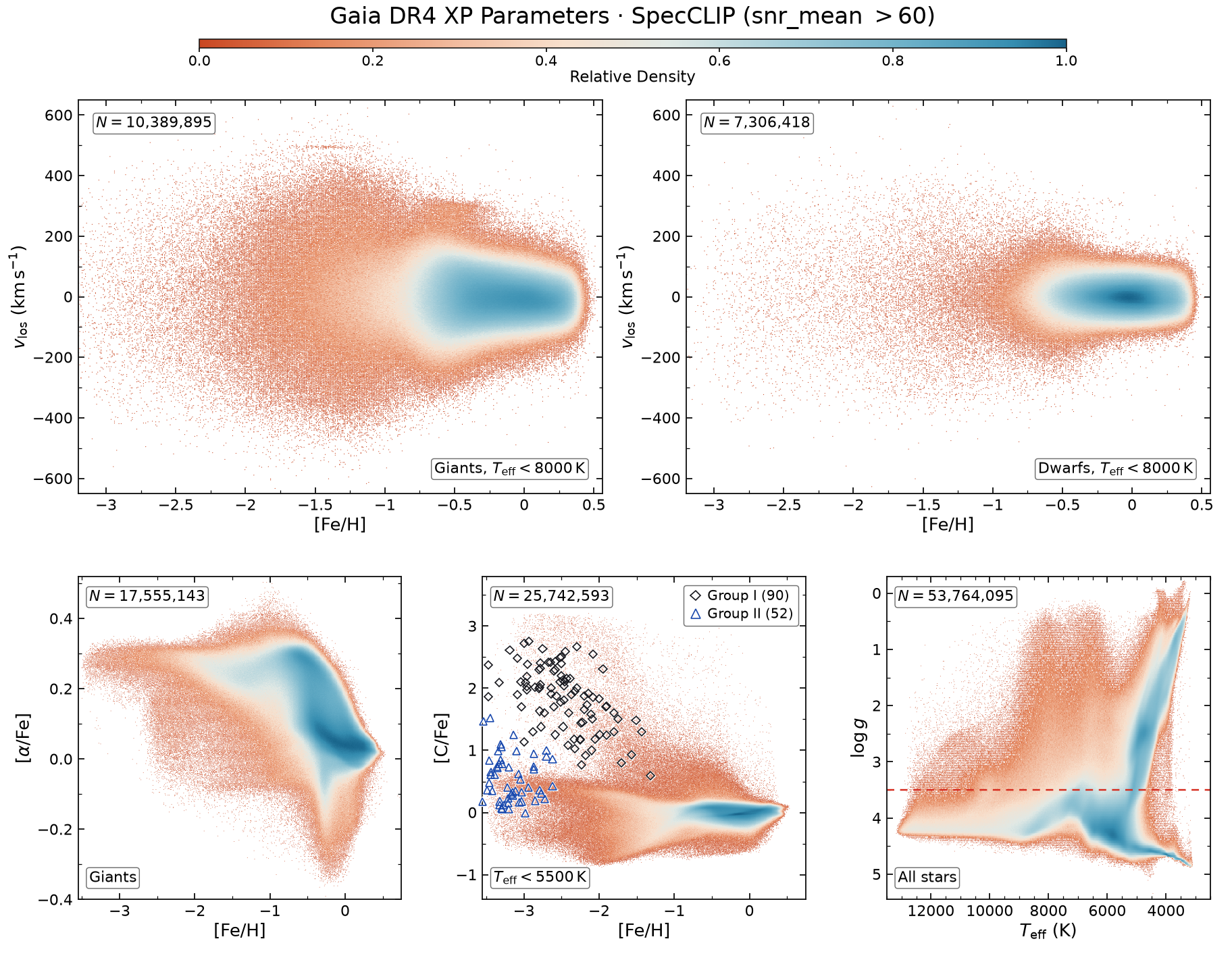}
\caption{Distributions of SpecCLIP stellar parameters and Gaia radial velocities for DR4 XP sources with \texttt{xp\_snr\_mean} $>60$.
The upper panels show $v_{\rm los}$ versus $[\mathrm{Fe/H}]$ for giants (left) and dwarfs (right) with $T_{\rm eff}<8000\,\mathrm{K}$.
Only these panels require more than 10 radial-velocity transits, $0<\sigma_v<2\,\mathrm{km\,s^{-1}}$, and no double-lined binary flag.
The lower panels show $[\alpha/\mathrm{Fe}]$ versus $[\mathrm{Fe/H}]$ for all giants (left), $[\mathrm{C/Fe}]$ versus $[\mathrm{Fe/H}]$ for all stars with $T_{\rm eff}<5500\,\mathrm{K}$ (middle), and the $T_{\rm eff}$--$\log g$ diagram for the full sample (right).
In the lower middle panel, the upper branch at low metallicity overlaps the locus of Group~I and Group~II carbon-enhanced metal-poor (CEMP) stars \citep{SCYoon16}. Note that the [C/Fe] estimates have not been corrected for the effects of stellar evolution stage.
The red dashed line in the lower right panel separates giants ($\log g\leq3.5$) from dwarfs ($\log g>3.5$).
Colors encode $\log n/\log n_{\max}$, where $n$ is the number of stars per bin.
The upper panels share a common maximum, while each lower panel uses its own.}
\label{fig:xp_snr60_distributions}
\end{figure*}

The unprecedented scale and homogeneous stellar parameter estimates of the SpecCLIP parameter catalog open new opportunities for studies of stellar populations across the Milky Way. Figure~\ref{fig:xp_snr60_distributions} illustrates how the catalog can be used to study the chemistry and kinematics of Galactic stellar populations. 

Of the 53,764,095 stars with $\mathtt{xp\_snr\_mean}>60$,
10,389,895 giants and 7,306,418 dwarfs satisfy
$T_{\rm eff}<8000\,\mathrm{K}$ and the radial-velocity
quality cuts. We require more than 10 \textit{Gaia}
radial-velocity transits, $0<\sigma_v<2\,\mathrm{km\,s^{-1}}$,
and no double-lined spectroscopic binary flag. In both groups, the distribution of \textit{Gaia} line-of-sight velocities broadens toward lower SpecCLIP metallicity, reflecting the increasing contribution of the kinematically hotter Galactic halo population \citep[cf.][]{SCHuang22}.

The chemical abundance distributions reveal prominent signatures of Galactic chemical evolution, including the enhanced $[\alpha/\mathrm{Fe}]$ sequence at subsolar metallicities and a distinct carbon-enhanced population in the metal-poor regime. The well-defined stellar evolutionary sequences in the $T_{\rm eff}$--$\log g$ diagram further enable the selection of stars at different evolutionary stages. Together, these distributions illustrate the potential of the catalog for disentangling Galactic stellar populations, linking their chemical and dynamical properties, and identifying rare stellar populations for dedicated follow-up studies.

\subsection{Complementary Stellar and Galactic Data Products}

Building on the SpecCLIP parameter catalog, a series of companion studies extends the catalog beyond stellar atmospheric parameters and chemical abundances to provide distances, intrinsic stellar properties, dedicated stellar tracer samples, and three-dimensional dust maps.

Deng et al.~(2026, submitted) combine Gaia DR4 parallaxes with chemically informed stellar population priors to derive Bayesian distance estimates for Gaia XP sources. The incorporation of stellar population information provides additional constraints on stellar distances, particularly for sources with limited parallax precision.

Combining metallicities from the SpecCLIP catalog with intrinsic colors and absolute magnitudes derived from \emph{Gaia} photometry, SpecCLIP reddening estimates, and distances from Deng et al.~(2026, submitted), Feng et al.~(2026, submitted) perform Bayesian isochrone fitting for more than $3.6\times10^8$ stars, yielding estimates of stellar ages, masses, and radii, as well as isochrone-based estimates of effective temperatures and surface gravities. In particular, this large sample includes a subsample of approximately $10^7$ main-sequence turn-off and subgiant stars whose ages are particularly well constrained by isochrone fitting.

Sun et al.~(2026, submitted) construct a high-purity sample
of metal-poor red giant branch (RGB) candidates covering the full sky
at $|b|>20^\circ$, with photometric distances derived from empirical
metallicity-dependent RGB fiducials. The resulting catalog contains
approximately $7.4\times10^5$ RGB candidates beyond 10~kpc, including
937 candidates beyond 100~kpc. This sample substantially extends the
spatial reach of chemically characterized stellar populations into
the distant Galactic halo.

Using these distance estimates together with the SpecCLIP reddening measurements, Zhang et al.~(2026, submitted) construct a high-precision three-dimensional dust map of the Milky Way. The resulting map provides new opportunities to investigate the spatial distribution of interstellar dust, resolve structures in the interstellar medium, and improve extinction corrections for a wide range of astronomical observations.

\subsection{Prospects for Stellar and Galactic Astrophysics}

The combination of stellar atmospheric parameters, chemical abundances, distances, reddening, and fundamental stellar properties for an unprecedented number of stars establishes the SpecCLIP parameter catalog and its complementary data products as a foundation for a broad range of astrophysical investigations.

Within the Milky Way, these catalogs will enable detailed mapping of the stellar disk and bulge, reconstruction of their star-formation and chemical enrichment histories, identification of stellar streams and accretion debris throughout the halo, and investigation of the spatial distribution and evolution of interstellar dust. They will also facilitate systematic searches for rare stellar populations and provide new opportunities to investigate stellar evolution, binary and multiple stellar systems, and the demographics of exoplanets across different Galactic environments. In particular, when combined with large-scale exoplanet surveys, the homogeneous stellar properties will enable statistical studies of planet occurrence as a function of host-star mass, metallicity, age, and Galactic population.

The scientific reach of these data products will extend well beyond Galactic archaeology, providing a common observational foundation for population-level studies across stellar astrophysics, Galactic astronomy, and planetary science.

\section{Summary and Conclusions}\label{sec:summary}

In this work, we have applied SpecCLIP to the mean XP spectra of over 1.45 billion sources in \textit{Gaia} DR4 to construct a large-scale parameter catalog of stellar atmospheric parameters ($T_{\rm eff}$, $\log g$, and [Fe/H]), elemental abundance ratios ([$\alpha$/Fe], [C/Fe], and [N/Fe]), and interstellar extinction $E (BP - RP)$. For red giant stars, we also provide estimates of asteroseismic parameters ($\nu_{\max}$, $\Delta\nu$, and $\Delta\Pi_1$), stellar masses, and radii. Based on the inferred asteroseismic parameters, we further identify a sample of red clump stars and provide a catalog of these stars along with their distance estimates (see Appendices~\ref{app:rc_selection} and~\ref{app:vac_columns}). The performance of the catalog has been extensively assessed through comparisons with external spectroscopic and photometric measurements, as well as independent tests using Galactic star clusters and wide binaries. Our main results are summarized as follows:

\begin{enumerate}

\item Comparisons with GALAH DR3 and DR4 yield scatters of 116.1~K in $T_{\rm eff}$, 0.138~dex in $\log g$, and 0.073~dex in [Fe/H]. The corresponding scatters in [$\alpha$/Fe], [C/Fe], and [N/Fe] are 0.066, 0.083, and 0.138~dex, respectively. The SpecCLIP [N/Fe] estimates exhibit a systematic positive offset relative to both GALAH and the LAMOST DR9 DD-Payne catalog, suggesting that caution is warranted when using these estimates (Sections~\ref{sec:galah_compare} and~\ref{sec:dr9_boss_compare}).

\item For stars common to the SpecCLIP and GSP-Phot catalogs and GALAH DR4, SpecCLIP achieves a substantially smaller [Fe/H] scatter than GSP-Phot (0.073 versus 0.144~dex), whereas GSP-Phot yields a smaller $\log g$ scatter (0.079 versus 0.138~dex). The latter difference likely reflects, at least in part, the additional constraints from \textit{Gaia} parallaxes and stellar isochrones employed by GSP-Phot, whereas SpecCLIP relies solely on XP spectra. Incorporating similar constraints into SpecCLIP could further improve its $\log g$ estimates. The two catalogs achieve comparable precision in $T_{\rm eff}$, with their scatters differing by only 2~K.

\item Comparisons with spectroscopic metallicities of Galactic star clusters and photometric metallicity estimates from PRISTINE further demonstrate the reliability of the SpecCLIP metallicities, including those in the metal-poor regime. For 43,449 metal-poor stars in common with PRISTINE, the [Fe/H] scatter is 0.185~dex, with mean offsets of $+0.051$~dex for giants and $-0.104$~dex for dwarfs. 

\item Wide binaries provide an independent assessment of the internal consistency of the SpecCLIP estimates. For pairs with $\mathtt{xp\_snr\_mean}_{\min}>60$, the scatters in the [Fe/H] differences between the two components are 0.112~dex for giant--dwarf pairs and 0.101~dex for dwarf--dwarf pairs. The corresponding scatters in the signed $E(BP-RP)$ differences are 0.022 and 0.019~mag, respectively. Empirical uncertainties in the SpecCLIP estimates as a function of \texttt{xp\_snr\_mean} of XP spectra are characterized in Appendix~\ref{sec:xp_uncertainty}.

\end{enumerate}

With its unprecedented sample size and homogeneous estimates of stellar atmospheric parameters, chemical abundances, and reddening, the SpecCLIP Gaia DR4 XP catalog provides a powerful resource for Galactic archaeology, studies of stellar populations and evolution, the identification of chemically peculiar and extremely metal-poor stars, and the mapping of the three-dimensional distribution of interstellar dust.

The data products associated with this work will be made publicly available through our project website (\url{https://nadc.china-vo.org/data/specclip/}).%
The public release is restricted to sources with \texttt{xp\_snr\_mean} $>10$ and comprises three main components: (1) the main SpecCLIP Gaia DR4 XP stellar-parameter catalog, containing 390,687,276 stars; (2) the RGB asteroseismic catalog; and (3) the metal-poor RGB candidate catalog (Sun et al., submitted). The main catalog also incorporates the Bayesian stellar distances derived in Paper~II (Deng et al. 2026, submitted) and the stellar ages, masses, and radii inferred through isochrone fitting in Paper~III (Feng et al. 2026, submitted). The data models of the first two catalogs are described in Appendix~\ref{app:vac_columns}. The full catalog of stellar parameter estimates for 1,455,903,019 Gaia XP sources, including those with lower spectral S/N, is available upon request by contacting the authors.

\begin{acknowledgments}
Y.H. acknowledges the support from the National Science Foundation of China (NSFC grant No. 12422303), the National Key R\&D Programme of China (grant No. 2025YFF0510603), and the Fundamental Research Funds for the Central Universities (grant Nos. 118900M122, E5EQ3301X2, and E4EQ3301X2). X.Z. has been supported by a grant from Schmidt Sciences.

The Guoshoujing Telescope (the Large Sky Area Multi-object Fiber Spectroscopic Telescope LAMOST) is a National Major Scientific Project built by the Chinese Academy of Sciences. Funding for the project has been provided by the National Development and Reform Commission. LAMOST is operated and managed by the National Astronomical Observatories, Chinese Academy of Sciences.

This work has made use of data from the European Space
Agency (ESA) mission {\it Gaia}
(\url{https://www.cosmos.esa.int/gaia}), processed by
the {\it Gaia} Data Processing and Analysis Consortium
(DPAC,
\url{https://www.cosmos.esa.int/web/gaia/dpac/consortium}).
Funding for the DPAC has been provided by national
institutions, in particular the institutions
participating in the {\it Gaia} Multilateral Agreement.
\end{acknowledgments}

\facilities{Gaia, LAMOST, AAT (HERMES), CFHT (MegaCam), VLT (FLAMES)}

\software{Astropy \citep{2013A&A...558A..33A,2018AJ....156..123A,2022ApJ...935..167A},
          Dustmaps \citep{2018JOSS....3..695G},
          Matplotlib \citep{2007CSE.....9...90H},
          multiprocessing \citep{mckerns2012building},
          NumPy \citep{2020Natur.585..357H},
          pandas \citep{2022zndo...3509134T},
          Scikit-learn \citep{2011JMLR...12.2825P},
          SciPy \citep{2020NaMet..17..261V},
          Topcat \citep{2005ASPC..347...29T},
          dustmaps3d \citep{2025ApJS..280...15W}}

\clearpage
\appendix
\section{Asteroseismic Estimates from XP Spectra and Red Clump Selection}\label{app:rc_selection}
\restartappendixnumbering
\begingroup
\small
\textit{Calibration.} We extended the LAMOST analysis of \citet{SCZhao26} to XP spectra using 16,047 \textit{Kepler} giants. Our targets were $M$, $R$, $\nu_{\max}$, $\Delta\nu$ \citep{SCYu18}, and alias-free asymptotic dipole spacing $\Delta\Pi_1$ \citep{SCVrard16}. Disjoint HEALPix cells ($N_{\rm side}=32$, \citealt{SCGorski05}) yielded 10,483 training, 3,211 validation, and 2,353 test stars. We trained three five-output MLPs (128 and 64 hidden units) on standardized XP embeddings, masked missing labels in the Huber loss, and averaged predictions in log space. The upper panels
of Figure~\ref{fig:xp_seismic_rc} compare five predicted quantities with independent test-set measurements.

\textit{Giant selection.} We first select a broad sample of red giant candidates using the preliminary XP-based stellar parameters, requiring \texttt{xp\_snr\_mean} $>10$, $0.75\leq C_0\leq2.40$, and $0.8\leq\log g\leq\min[3.5,3.2+1.2(C_0-0.75)]$, where $C_0=G_{\rm BP}-G_{\rm RP}-\max[0,E(BP-RP)]$ is the dereddened color. For stars with positive parallaxes, relative parallax uncertainties below $10\%$, and reliable extinction estimates, we further require $M_{G,0}\leq3+1.2(C_0-1)$ to remove fainter main-sequence and turnoff stars that may enter the sample owing to uncertainties in the XP-based $\log g$ estimates. For the remaining stars, for which the absolute-magnitude criterion cannot be reliably applied, we impose a more stringent requirement of \texttt{xp\_snr\_mean} $>30$ to ensure more precise $\log g$ estimates and thereby suppress contamination from main-sequence and turnoff stars.

\textit{Red clump selection.} Red clump (RC) and red giant branch (RGB) stars can be distinguished in the $\Delta\nu$--$\Delta\Pi_1$ plane \citep{SCBedding11}. RC stars are of particular interest because of their utility as standard candles. To establish a data-driven selection criterion, we identify the density peak associated with RC stars in the predicted $\Delta\nu$--$\Delta\Pi_1$ plane using 962,758 nearby giants with \texttt{xp\_snr\_mean} $>100$ and adopt the contour at half the peak density as the empirical RC selection boundary (left panel of the second row of Figure~\ref{fig:xp_seismic_rc}). The middle panel of Figure~\ref{fig:xp_seismic_rc} shows a zoomed-in view of this region for stars with \texttt{xp\_snr\_mean} $>60$. Applying this criterion to all giant candidates with \texttt{xp\_snr\_mean} $>10$ and available $\Delta\nu$ and $\Delta\Pi_1$ estimates yields 1,650,787 RC candidates.
To assess the purity of the RC sample, we select 611,043 candidates with \texttt{xp\_snr\_mean} $>60$ and $0<d_{\rm 3D}<4$~kpc, for which the parallax-based distances are generally well constrained. These stars exhibit a prominent RC feature in the color--absolute magnitude diagram (right panel of the second row of Figure~\ref{fig:xp_seismic_rc}). By defining an empirical selection box around the RC feature and subtracting the background contamination estimated from two adjacent 0.55~mag sidebands, we obtain a photometrically estimated RC purity of $89.7\%$.
For these RC candidates, photometric distances can readily be estimated by combining their 2MASS $K_s$-band photometry with the RC absolute magnitude calibration of \citet{2012MNRAS.419.1637L}, $M_{K_s}=-1.613$~mag, and correcting for interstellar extinction using the SpecCLIP reddening estimates.

\par
\setlength{\intextsep}{6pt}
\begin{figure}[!htb]
\centering
\includegraphics[width=.935\linewidth]{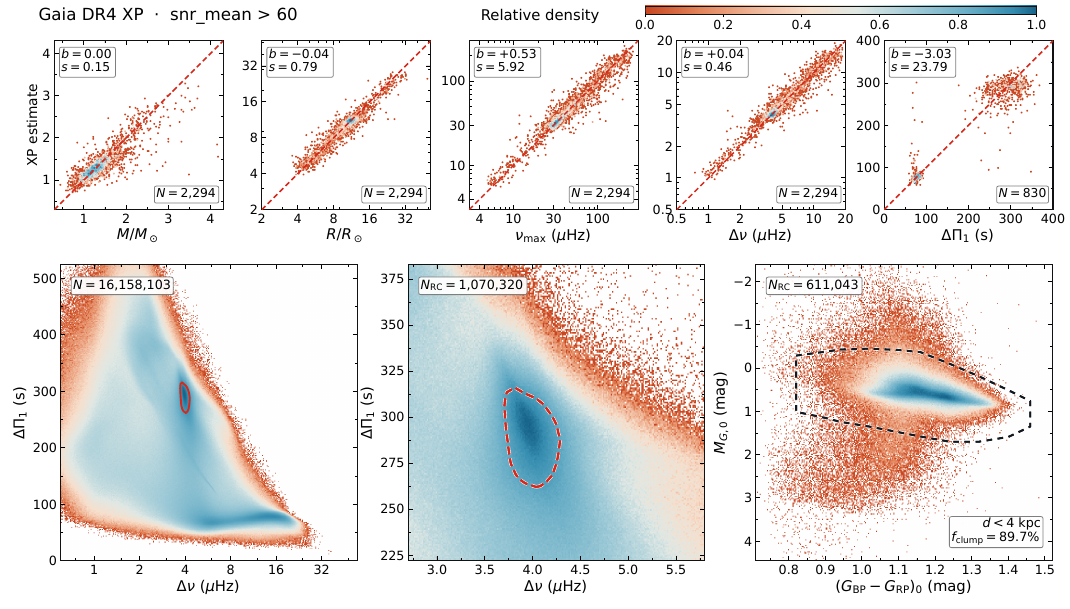}
\caption{Validation of XP-based asteroseismic parameters and red clump (RC) selection for stars with $\mathtt{xp\_snr\_mean}>60$.
\textit{Top:} Comparison of XP-based estimates of stellar mass ($M$), radius ($R$), $\nu_{\max}$, $\Delta\nu$, and $\Delta\Pi_1$ with \textit{Kepler} measurements, from left to right. The validation samples comprise 2,294 stars for the first four parameters and 830 stars for $\Delta\Pi_1$. Red dashed lines denote the one-to-one relations.
\textit{Bottom:} Distribution of giant candidates with $\mathtt{xp\_snr\_mean}>60$ in the predicted $\Delta\nu$--$\Delta\Pi_1$ plane (left).The red contour corresponds to half the peak stellar density in the $\Delta\nu$--$\Delta\Pi_1$ plane and defines our empirical RC selection boundary. A zoomed-in view of the RC selection region enclosed by the red contour (middle), and the dereddened color--absolute magnitude diagram of RC candidates within 4~kpc (right). The black dashed boundary delineates the photometric RC region. Of the 611,043 nearby RC candidates, 609,097 lie within the displayed range. The estimated RC purity after background subtraction is 89.7\%. Colors represent relative stellar density.}
\label{fig:xp_seismic_rc}
\end{figure}
\endgroup

\section{Catalog Data Model}\label{app:vac_columns}
\restartappendixnumbering

We provide two catalogs, each with its own column numbering. The publicly released main SpecCLIP \textit{Gaia} DR4 XP stellar-parameter catalog contains 390,687,276 stars with \texttt{xp\_snr\_mean} $>10$. Its 66 columns (Table~\ref{tab:vac_columns}) provide source identifiers and positions, mean XP spectral S/N, stellar atmospheric parameters, chemical abundance ratios, interstellar reddening, photometry, and astrometry, as well as Bayesian distance estimates from Paper~II (Deng et al. 2026, submitted) and stellar ages, masses, and radii derived through isochrone fitting in Paper~III (Feng et al. 2026, submitted), together with their associated uncertainties and quality flags. Appendix~\ref{sec:xp_uncertainty} describes the calibration of the XP-based parameter uncertainties.

The RGB asteroseismic catalog contains 32,741,294 giant candidates selected 
from the main catalog following the criteria described in 
Appendix~\ref{app:rc_selection}. Table~\ref{tab:vac_seismic} describes its 
eight columns. Column~1 (\texttt{source\_id}) links each star to
the main catalog. Columns~2--6 give the XP-based estimates of stellar mass, radius, $\nu_{\max}$, $\Delta\nu$, and $\Delta\Pi_1$, respectively. Column~7 (\texttt{RC\_flag}) identifies the
1,650,787 RC candidates. Column~8 gives the mean XP S/N (\texttt{xp\_snr\_mean}).

\begin{table}[!p]
\centering
\caption{Column definitions for the main SpecCLIP \textit{Gaia} DR4 XP stellar-parameter catalog}\label{tab:vac_columns}
\fontsize{7}{8}\selectfont
\ifdefined\extrarowheight\setlength{\extrarowheight}{0pt}\fi
\setlength{\tabcolsep}{2pt}
\renewcommand{\arraystretch}{0.80}
\begin{tabular*}{\linewidth}{@{\extracolsep{\fill}}rllcl@{}}
\hline\hline
\textbf{No.} & \textbf{Column} & \textbf{Type} & \textbf{Unit} & \textbf{Description} \\
\hline
\noalign{\vskip 1.5pt}
 1 & \texttt{source\_id} & Int64 & --- & Unique \textit{Gaia} DR4 identifier (signed 64-bit integer) \\
 2 & \texttt{ra} & Float64 & deg & ICRS right ascension at J2017.5 \\
 3 & \texttt{dec} & Float64 & deg & ICRS declination at J2017.5 \\
 4 & \texttt{l} & Float64 & deg & Galactic longitude \\
 5 & \texttt{b} & Float64 & deg & Galactic latitude \\
 6 & \texttt{xp\_snr\_mean} & Float64 & --- & Mean XP signal-to-noise ratio \\
\noalign{\vskip 1.4pt}
 7 & \texttt{teff} & Float32 & K & Effective temperature, $T_{\rm eff}$ \\
 8 & \texttt{teff\_unc} & Float64 & K & Empirical uncertainty in $T_{\rm eff}$ \\
 9 & \texttt{logg} & Float32 & --- & Logarithm of the surface gravity, $\log g$ (cgs) \\
10 & \texttt{logg\_unc} & Float64 & dex & Empirical uncertainty in $\log g$ \\
11 & \texttt{feh} & Float32 & dex & Metallicity [Fe/H]$^{a}$ \\
12 & \texttt{feh\_unc} & Float64 & dex & Empirical uncertainty in [Fe/H] \\
13 & \texttt{afe} & Float32 & dex & Abundance ratio [$\alpha$/Fe] \\
14 & \texttt{afe\_unc} & Float64 & dex & Empirical uncertainty in [$\alpha$/Fe] \\
15 & \texttt{cfe} & Float32 & dex & Abundance ratio [C/Fe] \\
16 & \texttt{cfe\_unc} & Float64 & dex & Empirical uncertainty in [C/Fe] \\
17 & \texttt{nfe} & Float32 & dex & Abundance ratio [N/Fe] \\
18 & \texttt{ebprp} & Float32 & mag & Color excess $E(G_{\rm BP}-G_{\rm RP})$ \\
19 & \texttt{ebprp\_unc} & Float64 & mag & Estimated single-star uncertainty in $E(BP-RP)$ \\
\noalign{\vskip 1.4pt}
20 & \texttt{G\_mean\_mag} & Float32 & mag & Mean \textit{Gaia} $G$ magnitude \\
21 & \texttt{G\_mean\_mag\_err} & Float64 & mag & Uncertainty in $G$ propagated from the mean flux error \\
22 & \texttt{BP\_mean\_mag} & Float32 & mag & Mean \textit{Gaia} $G_{\rm BP}$ magnitude \\
23 & \texttt{BP\_mean\_mag\_err} & Float64 & mag & Uncertainty in $G_{\rm BP}$ propagated from the mean flux error \\
24 & \texttt{RP\_mean\_mag} & Float32 & mag & Mean \textit{Gaia} $G_{\rm RP}$ magnitude \\
25 & \texttt{RP\_mean\_mag\_err} & Float64 & mag & Uncertainty in $G_{\rm RP}$ propagated from the mean flux error \\
26 & \texttt{ruwe} & Float64 & --- & Renormalized unit weight error of the astrometric solution \\
\noalign{\vskip 1.4pt}
27 & \texttt{chem\_pop} & Int8 & --- & Chemical population used to choose the spatial prior$^{b}$ \\
28 & \texttt{d\_3d\_50} & Float32 & pc & Median distance for the population-dependent 3D prior \\
29 & \texttt{d\_3d\_16} & Float32 & pc & 16th percentile of the 3D distance posterior \\
30 & \texttt{d\_3d\_84} & Float32 & pc & 84th percentile of the 3D distance posterior \\
31 & \texttt{d\_3d\_err} & Float32 & pc & Half-width of the 3D posterior interval, $(d_{\rm 3D,84}-d_{\rm 3D,16})/2$ \\
32 & \texttt{d\_3d\_flag} & Int8 & --- & Status of the 3D distance estimate$^{c}$ \\
\noalign{\vskip 1.4pt}
33 & \texttt{d\_flat\_50} & Float32 & pc & Median of the Flat distance posterior \\
34 & \texttt{d\_flat\_16} & Float32 & pc & 16th percentile of the Flat distance posterior \\
35 & \texttt{d\_flat\_84} & Float32 & pc & 84th percentile of the Flat distance posterior \\
36 & \texttt{d\_flat\_err} & Float32 & pc & Half-width of the Flat posterior interval, $(d_{\rm flat,84}-d_{\rm flat,16})/2$ \\
\noalign{\vskip 1.4pt}
37 & \texttt{flag\_astrometry} & Int8 & --- & Source of parallax, proper motions, and their uncertainties$^{d}$ \\
38 & \texttt{parallax} & Float64 & mas & Parallax before zero-point correction, $\varpi$ \\
39 & \texttt{parallax\_error} & Float32 & mas & Standard uncertainty in $\varpi$ \\
40 & \texttt{tentative\_parallax\_bias} & Float64 & mas & Parallax bias $\Delta\varpi$ used in $\varpi_{\rm corr}=\varpi-\Delta\varpi$ \\
41 & \texttt{pmra} & Float64 & mas yr$^{-1}$ & Proper motion in right ascension \\
42 & \texttt{pmra\_error} & Float32 & mas yr$^{-1}$ & Standard uncertainty in $\mu_{\alpha *}$ \\
43 & \texttt{pmdec} & Float64 & mas yr$^{-1}$ & Proper motion in declination \\
44 & \texttt{pmdec\_error} & Float32 & mas yr$^{-1}$ & Standard uncertainty in $\mu_\delta$ \\
45 & \texttt{astrometric\_params} & Int64 & --- & Bit mask of fitted astrometric parameters \\
46 & \texttt{unreliable\_astrometry} & Boolean & --- & True for a solution flagged as unreliable. A null indicates unknown status \\
47 & \texttt{astrometric\_gof\_al} & Float64 & --- & Along-scan goodness of fit of the astrometric solution \\
48 & \texttt{nu\_eff\_used\_in\_astrometry} & Float64 & $\mu$m$^{-1}$ & Effective wavenumber used in the astrometric solution \\
49 & \texttt{pseudocolour} & Float64 & $\mu$m$^{-1}$ & Pseudocolor inferred from the astrometric solution \\
\noalign{\vskip 1.4pt}
50 & \texttt{iso\_age\_p16}          & Float64 & Gyr          & 16th percentile of stellar age \\
51 & \texttt{iso\_age\_p50}          & Float64 & Gyr          & Median stellar age \\
52 & \texttt{iso\_age\_p84}          & Float64 & Gyr          & 84th percentile of stellar age \\
\noalign{\vskip 1.2pt}
53 & \texttt{iso\_mini\_p16}         & Float64 & $M_{\odot}$  & 16th percentile of initial stellar mass \\
54 & \texttt{iso\_mini\_p50}         & Float64 & $M_{\odot}$  & Median initial stellar mass \\
55 & \texttt{iso\_mini\_p84}         & Float64 & $M_{\odot}$  & 84th percentile of initial stellar mass \\
\noalign{\vskip 1.2pt}
56 & \texttt{iso\_radius\_p16}       & Float64 & $R_{\odot}$  & 16th percentile of stellar radius \\
57 & \texttt{iso\_radius\_p50}       & Float64 & $R_{\odot}$  & Median stellar radius \\
58 & \texttt{iso\_radius\_p84}       & Float64 & $R_{\odot}$  & 84th percentile of stellar radius \\
\noalign{\vskip 1.2pt}
59 & \texttt{iso\_teff\_p16}         & Float64 & K            & 16th percentile of effective temperature \\
60 & \texttt{iso\_teff\_p50}         & Float64 & K            & Median effective temperature \\
61 & \texttt{iso\_teff\_p84}         & Float64 & K            & 84th percentile of effective temperature \\
\noalign{\vskip 1.4pt}
62 & \texttt{iso\_logg\_p16}         & Float64 & ---          & 16th percentile of $\log g$ \\
63 & \texttt{iso\_logg\_p50}         & Float64 & ---          & Median $\log g$ \\
64 & \texttt{iso\_logg\_p84}         & Float64 & ---          & 84th percentile of $\log g$ \\
\noalign{\vskip 1.2pt}
65 & \texttt{age\_recom}                & UInt8   & ---          & Recommended sample flag (1 = yes, 0 = no) \\
66 & \texttt{age\_valid}             & UInt8   & ---          & Valid age estimate flag (1 = yes, 0 = no) \\
\noalign{\vskip 1.5pt}
\hline
\end{tabular*}\par
\vspace{3pt}
\begin{minipage}{\linewidth}
\fontsize{7}{8}\selectfont
\raggedright
\setlength{\parskip}{0pt}
\setlength{\parindent}{0pt}
\textit{Notes.}\enspace 
\hangindent=1em $^{a}$ The [Fe/H] estimates for stars
with $T_{\rm eff}>8000$~K should be used with caution.\par
\hangindent=1em $^{b}$ Population codes are 0 (unclassified), 1 (low-$\alpha$ disk), 2 (high-$\alpha$ disk), and 3 (halo, [Fe/H] $<-1.2$).\par
\hangindent=1em $^{c}$ The codes are 0 (success), 1 (posterior boundary warning, estimate retained), and 2 (invalid astrometric inputs, no distance estimate).\par
\hangindent=1em $^{d}$ Codes 0, 1, 2, and 3 denote \texttt{gaia\_source}, \texttt{JerkColour}, \texttt{OrbitalPoorlyConstrained}, and \texttt{AstroSpectroSB2}, respectively.\par
\end{minipage}
\end{table}

\begin{table}[!htb]
\centering
\caption{Column definitions for the RGB asteroseismic catalog}\label{tab:vac_seismic}
\fontsize{8}{8.55}\selectfont
\setlength{\tabcolsep}{2pt}
\renewcommand{\arraystretch}{1.00}
\begin{tabular*}{\linewidth}{@{\extracolsep{\fill}}rllcl@{}}
\hline\hline
No. & Column & Type & Unit & Description \\
\hline
\noalign{\vskip 1.5pt}
1 & \texttt{source\_id} & Int64 & --- &
\textit{Gaia} DR4 source identifier \\
 2 & \texttt{mass\_nn} & Float32 & $M_\odot$ & XP estimate of stellar mass, $M$ \\
 3 & \texttt{radius\_nn} & Float32 & $R_\odot$ & XP estimate of stellar radius, $R$ \\
 4 & \texttt{numax\_nn} & Float32 & $\mu$Hz & Predicted frequency of maximum oscillation power, $\nu_{\max}$ \\
 5 & \texttt{delta\_nu\_nn} & Float32 & $\mu$Hz & Predicted large frequency separation, $\Delta\nu$ \\
 6 & \texttt{delta\_pi1\_nn} & Float32 & s & Predicted asymptotic dipole gravity-mode period spacing, $\Delta\Pi_1$ \\
 7 & \texttt{RC\_flag} & Int8 & --- & Red clump candidate flag$^{a}$ \\
 8 & \texttt{xp\_snr\_mean} & Float64 & --- &
Mean XP signal-to-noise ratio \\
\noalign{\vskip 1.5pt}
\hline
\end{tabular*}\par
\vspace{3pt}
\begin{minipage}{\linewidth}
\fontsize{8}{8.7}\selectfont
\raggedright
\textit{Note.} $^{a}$ A value of 0 indicates a star outside the RC selection contour,
and a value of 1 identifies an RC candidate inside the contour (Appendix~\ref{app:rc_selection}).
\end{minipage}
\end{table}

\restartappendixnumbering

\section{Empirical Uncertainties of the XP Estimates}\label{sec:xp_uncertainty}
\restartappendixnumbering
\renewcommand{\theHequation}{\thesection.\arabic{equation}}

\subsection{Calibration and Validation Samples}

We empirically calibrate the random uncertainties of the SpecCLIP atmospheric parameters and chemical abundances through comparisons with external spectroscopic and wide binary catalogs. We estimate the uncertainties by subtracting the contribution of the reference measurement uncertainties in quadrature from the scatter of the residuals. The adopted reference catalogs are LAMOST DR9 DD-Payne for $T_{\rm eff}$, $\log g$, and $\mathrm{[Fe/H]}$, GALAH DR3 for $[\alpha/\mathrm{Fe}]$, and BOSS and GALAH DR4 for $\mathrm{[C/Fe]}$. Reddening uncertainties are instead estimated from wide binaries whose components have comparable XP spectral S/N. Assuming negligible differential reddening and independent measurement errors of comparable magnitude, we adopt the standard deviation of the reddening differences between the two components divided by $\sqrt{2}$ as the uncertainty of individual reddening estimates. No empirical uncertainties are assigned to $\mathrm{[N/Fe]}$.

For the parameter uncertainty calibration, we require \texttt{xp\_snr\_mean} $>0$, $0<\texttt{ruwe}\leq1.4$, and positive uncertainties in the reference catalogs. We select LAMOST spectra with a $g$-band S/N greater than 30 and GALAH spectra with a mean S/N across the four CCDs greater than 30 for DR3 and 50 for DR4. The resulting LAMOST sample contains 1,774,647 stars and extends to lower XP spectral S/N than the sample used in Section~\ref{sec:dr9_boss_compare}.

Based on the SpecCLIP parameters, we divide the stars into dwarfs ($\log g>3.5$) and giants ($\log g\leq3.5$). For the uncertainty calibration of $\mathrm{[Fe/H]}$, $[\alpha/\mathrm{Fe}]$, and $\mathrm{[C/Fe]}$, each group is further divided into three metallicity regimes: metal-poor ($\mathrm{[Fe/H]}<-0.5$), intermediate-metallicity ($-0.5\leq\mathrm{[Fe/H]}\leq0$), and metal-rich ($\mathrm{[Fe/H]}>0$).

To independently validate the uncertainty models, we partition the sky into 768 equal-area HEALPix pixels with $N_{\rm side}=8$, randomly selecting 614 pixels (approximately 80\%) for calibration and reserving the remaining 154 pixels (approximately 20\%) as held-out validation regions. The same spatial partition is adopted for all stellar parameters. Within each stellar group, the calibration and validation samples are separately sorted by \texttt{xp\_snr\_mean}.

For each parameter $X$, we calculate the residuals $\Delta X=X_{\rm XP}-X_{\rm ref}$ and apply iterative $3\sigma$ clipping within each \texttt{xp\_snr\_mean} bin. Assuming independent measurement errors, we estimate the variance of the XP-based estimates by subtracting the contribution of the reference uncertainties from the residual variance:
\begin{equation}
\sigma_{X,\rm XP}^2=s^2(\Delta X)-\frac{1}{n}\sum_{i=1}^{n}\epsilon_{X,\rm ref,i}^2,
\label{eq:xp_unc_variance}
\end{equation}
where $n$ is the number of retained stars, $s^2(\Delta X)$ is the sample variance of the residuals, and $\epsilon_{X,\rm ref,i}$ is the reported reference uncertainty for the $i$th star. We retain only bins with positive variance estimates and adopt the median \texttt{xp\_snr\_mean} of the retained stars as the representative S/N of each bin. The resulting uncertainties characterize the random measurement errors and are insensitive to constant systematic offsets between the catalogs within each bin.

\begin{figure}[!htbp]
\centering
\includegraphics[width=.90\linewidth]{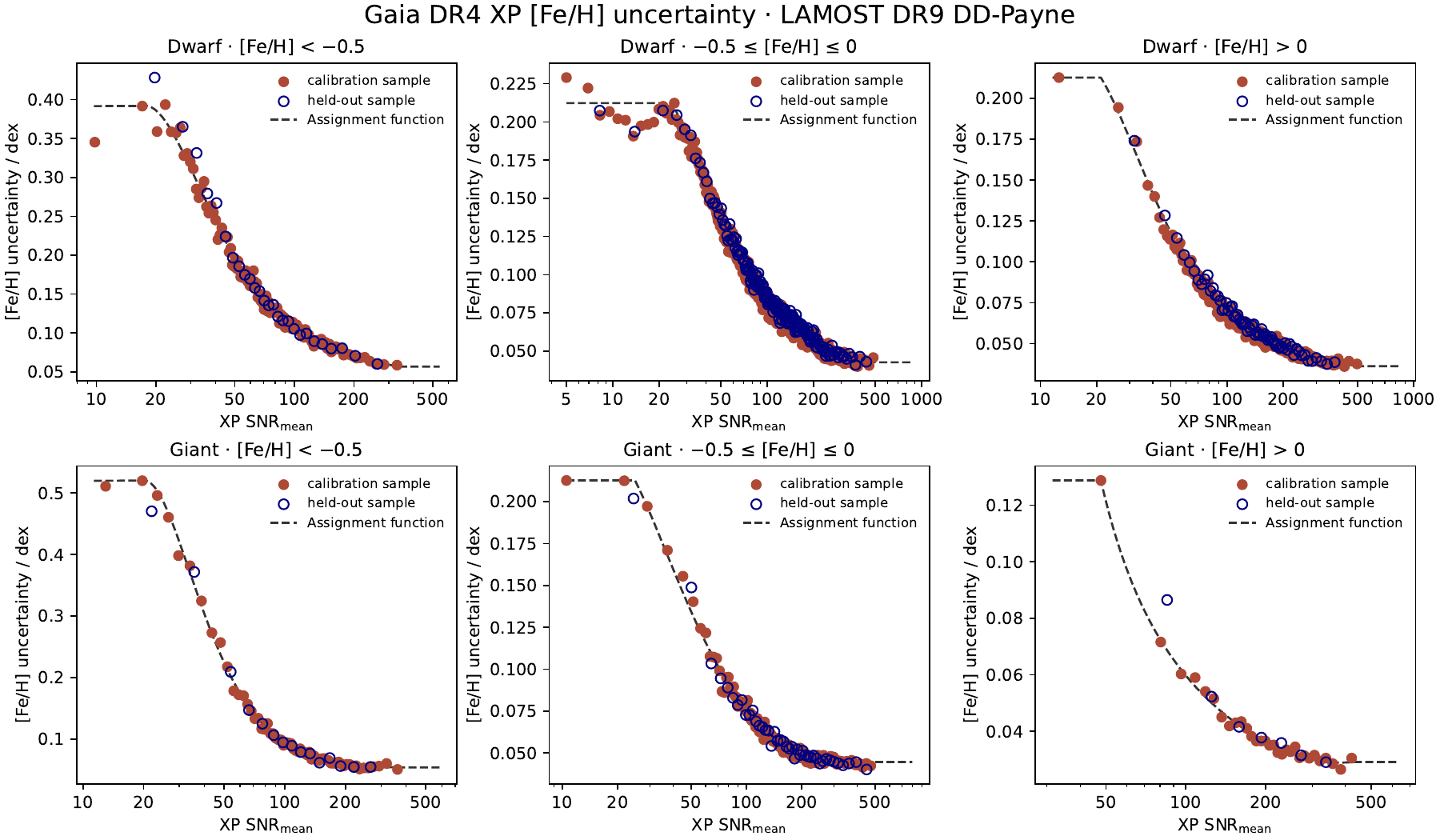}
\caption{Empirical uncertainties of the SpecCLIP $\mathrm{[Fe/H]}$ estimates as a function of \texttt{xp\_snr\_mean}, calibrated against the LAMOST DR9 DD-Payne catalog. The top and bottom rows correspond to dwarfs and giants, respectively, while the columns show the metal-poor, intermediate-metallicity, and metal-rich groups from left to right. Filled and open circles represent the uncertainty estimates from the calibration and held-out validation samples, respectively. Dashed curves indicate the adopted uncertainty relations, with constant extrapolations at the low- and high-S/N ends.}
\label{fig:feh_unc}
\end{figure}

\begin{figure}[!htbp]
\centering
\begin{minipage}[c]{.486\linewidth}
\centering
\includegraphics[width=\linewidth]{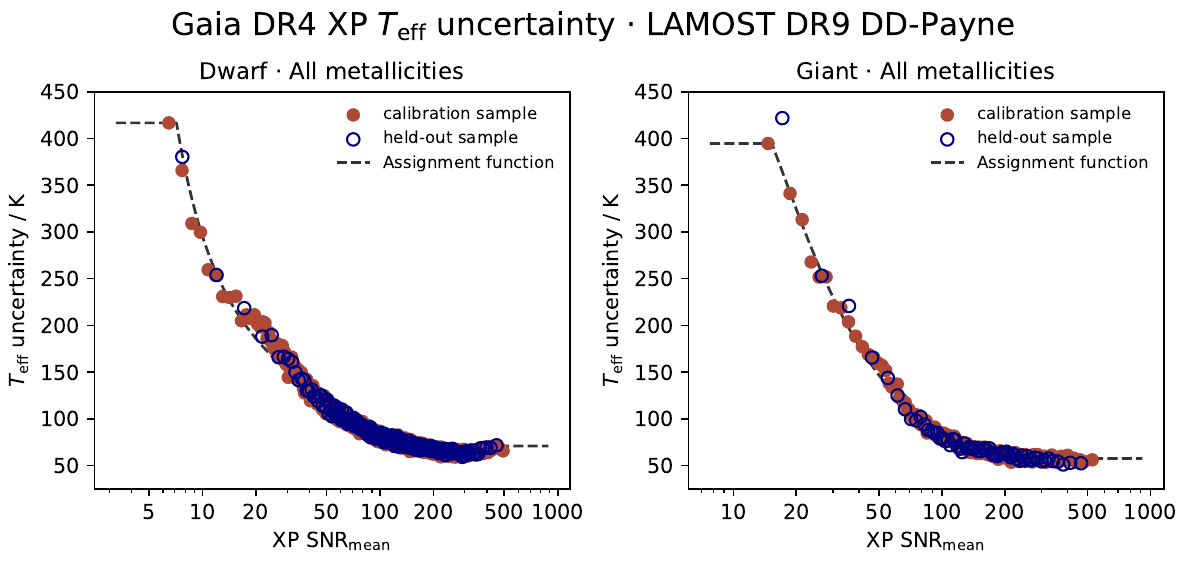}
\caption{Same as Figure~\ref{fig:feh_unc}, but for the empirical uncertainties in $T_{\rm eff}$ for dwarfs (left) and giants (right), without subdivision by metallicity.}
\label{fig:teff_unc}
\end{minipage}\hfill%
\begin{minipage}[c]{.486\linewidth}
\centering
\includegraphics[width=\linewidth]{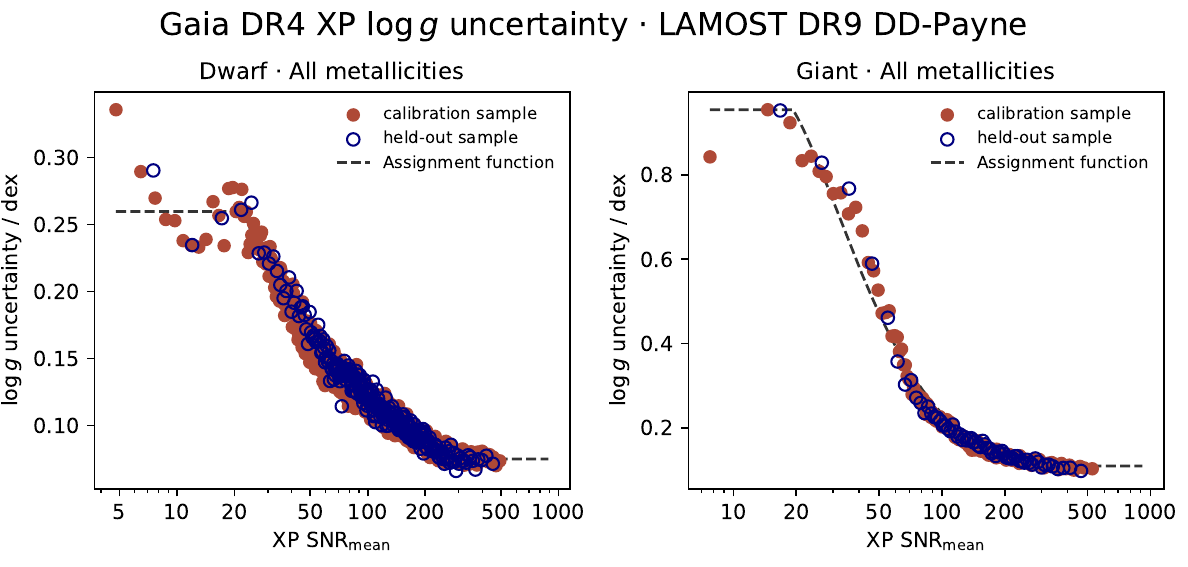}
\caption{Same as Figure~\ref{fig:teff_unc}, but for the empirical uncertainties in $\log g$.}
\label{fig:logg_unc}
\end{minipage}
\end{figure}

\begin{figure}[!htbp]
\centering
\includegraphics[width=.91\linewidth]{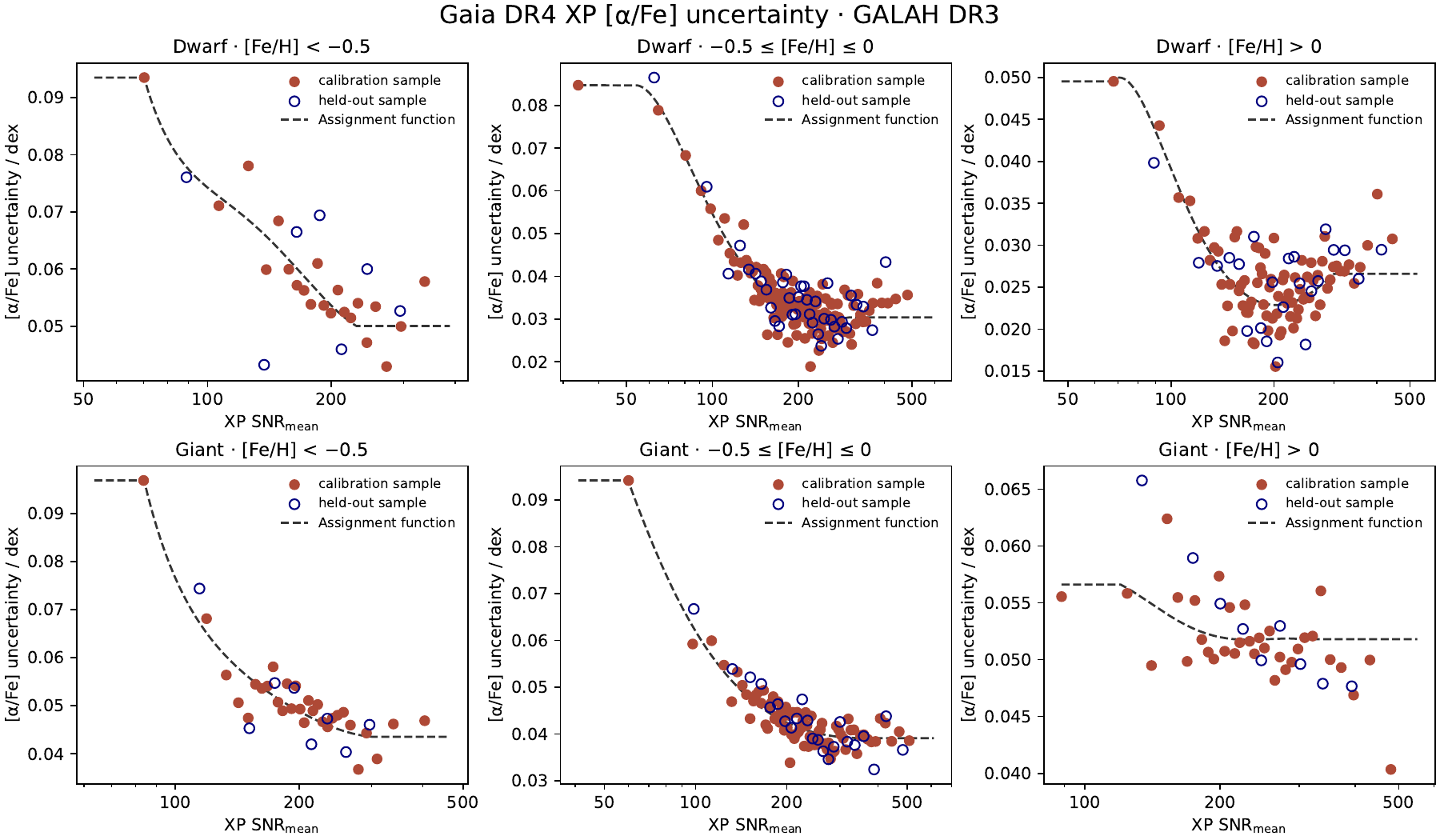}
\caption{Same as Figure~\ref{fig:feh_unc}, but for the empirical uncertainties in $[\alpha/\mathrm{Fe}]$, calibrated against GALAH DR3.}
\label{fig:afe_unc}
\end{figure}

For the atmospheric parameters, we adopt 1,000 stars per bin before clipping. For $[\alpha/\mathrm{Fe}]$ and $\mathrm{[C/Fe]}$ from BOSS, we adopt 200 stars per bin for metal-poor dwarfs and 500 for the remaining stellar groups. Figures~\ref{fig:feh_unc}--\ref{fig:afe_unc} show the uncertainty calibrations and the results for the held-out validation samples. 
The fitted relations generally agree with the uncertainty estimates derived from the held-out samples.
For example, at \texttt{xp\_snr\_mean} $\simeq100$, our model predicts a $\mathrm{[Fe/H]}$ uncertainty of 0.083~dex for intermediate-metallicity dwarfs, in excellent agreement with the value of 0.084~dex derived from the held-out sample. Similarly, for dwarfs across the full metallicity range, the predicted uncertainties of 85~K in $T_{\rm eff}$ and 0.119~dex in $\log g$ closely match the corresponding held-out values of 81~K and 0.115~dex. These comparisons demonstrate the reliability of our empirical uncertainty models.

\subsection{Dependence on Signal-to-noise Ratio}

We construct a continuous uncertainty relation, $\widehat{\sigma}_X(S)$, for each stellar parameter $X$, separately for dwarfs and giants and, where applicable, for each of the three metallicity groups defined above. Here, $S$ denotes the independent variable of the uncertainty relation, which is evaluated at the measured \texttt{xp\_snr\_mean} of each star.

We adopt a fourth-order polynomial in logarithmic space to describe the dependence of uncertainty on S/N, ensuring that the resulting uncertainty estimates remain positive. To avoid unreliable extrapolation at either end of the fitted range, we impose lower and upper limits, $S_{\rm lo}$ and $S_{\rm hi}$, beyond which the uncertainties are held constant at their respective boundary values. The uncertainty relation is expressed as
\begin{equation}
\begin{gathered}
S_* = \min\left[S_{\rm hi},\max(S_{\rm lo},S)\right],\\
u = \frac{\log_{10}S_*-m}{h},\\
\widehat{\sigma}_X(S) = 10^{\sum_{k=0}^{4}c_k u^k},
\end{gathered}
\label{eq:empirical_uncertainty_poly}
\end{equation}
where $m$ and $h$ are the normalization constants, and $c_k$ are the polynomial coefficients.

The polynomial coefficients are determined through weighted least-squares fitting to the empirical uncertainty estimates from the calibration samples. Because the calibration points are unevenly distributed in S/N, an unweighted fit would be dominated by densely sampled regions. To mitigate this effect, we divide the $\log_{10}S$ axis into intervals of width 0.1 and assign equal total weight to each occupied interval. Specifically, the weight assigned to each calibration point is inversely proportional to the number of calibration points within its interval. This weighting scheme ensures that different logarithmic S/N intervals contribute equally to the fit, irrespective of their sampling densities.

The lower and upper S/N limits, $S_{\rm lo}$ and $S_{\rm hi}$, are determined empirically for each uncertainty relation based on the behavior of the calibration data. Table~\ref{tab:uncertainty_coefficients} lists the adopted limits, normalization constants, and polynomial coefficients for all 19 uncertainty relations. For finite S/N values outside these limits, we adopt the uncertainty at the corresponding boundary.

\subsection{Carbon Abundances}

\begin{figure}[!htbp]
\centering
\includegraphics[width=.66\linewidth]{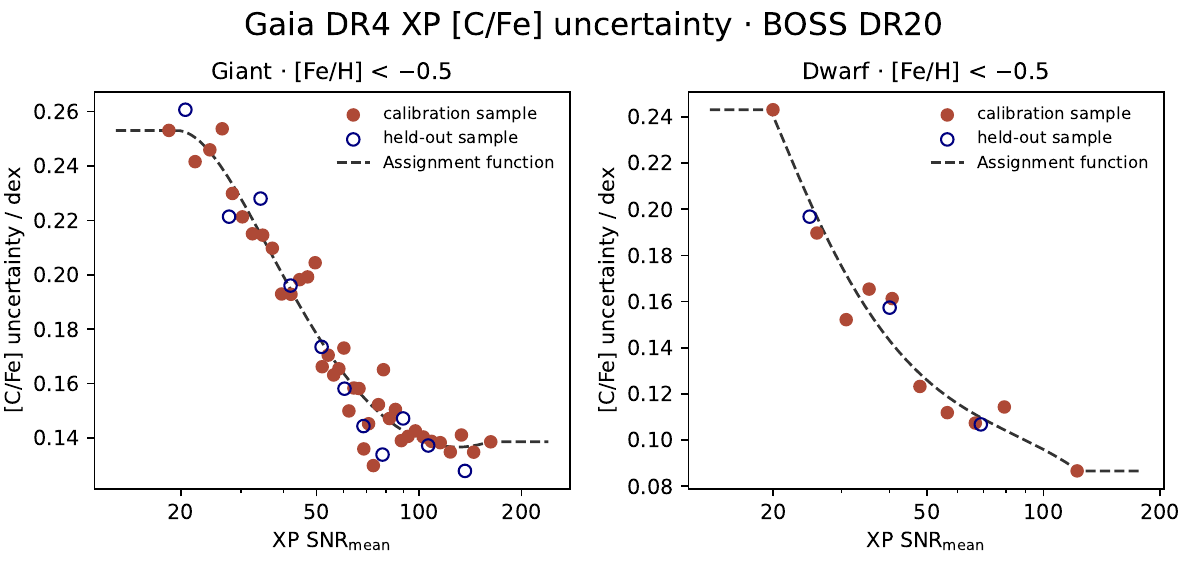}
\caption{Empirical uncertainties in the SpecCLIP $\mathrm{[C/Fe]}$ estimates for metal-poor stars ($\mathrm{[Fe/H]}<-0.5$), calibrated against BOSS DR20. The left and right panels correspond to giants and dwarfs, respectively. Symbols and dashed curves follow the conventions of Figure~\ref{fig:feh_unc}.}
\label{fig:cfe_unc}
\end{figure}

For metal-poor stars ($\mathrm{[Fe/H]}<-0.5$), we calibrate the $\mathrm{[C/Fe]}$ uncertainties against BOSS DR20 using the procedure described above (Figure~\ref{fig:cfe_unc}). 

At higher metallicities, we use GALAH DR4 to calibrate the [C/Fe] uncertainties separately for each combination of luminosity class and metallicity group. We adopt two constant uncertainties for the two signal-to-noise ranges $S \leq 100$ and $S > 100$, respectively (Table~\ref{tab:cfe_fixed}).

\begin{table}[!htbp]
\centering
\caption{Adopted XP $\mathrm{[C/Fe]}$ uncertainties (dex) calibrated against GALAH DR4 for different luminosity classes and metallicity groups at $\mathrm{[Fe/H]}\geq-0.5$.}
\label{tab:cfe_fixed}
\begin{tabular}{@{}llcc@{}}
\hline
 & & \multicolumn{2}{c}{\texttt{xp\_snr\_mean}} \\
Class & [Fe/H] group & $\leq 100$ & $>100$ \\
\hline
Dwarf & Intermediate & 0.1168 & 0.0422 \\
Dwarf & Rich         & 0.0565 & 0.0231 \\
Giant & Intermediate & 0.0791 & 0.0535 \\
Giant & Rich         & 0.0419 & 0.0375 \\
\hline
\end{tabular}
\end{table}

\subsection{Reddening}

For the reddening uncertainty calibration, we select 50,242 main-sequence wide-binary pairs from the catalog of \citet{2021MNRAS.506.2269E}. We require $0\leq R_{\rm chance\,align}<0.01$, where $R_{\rm chance\,align}$ is the chance-alignment statistic provided in their catalog, projected separations below 10,000~au, and $0<\texttt{ruwe}<1.4$ for both components. To ensure comparable spectral quality between the two components, we require positive values of \texttt{xp\_snr\_mean} for both stars and $\max(\texttt{xp\_snr\_mean}_1,\texttt{xp\_snr\_mean}_2)/\min(\texttt{xp\_snr\_mean}_1,\texttt{xp\_snr\_mean}_2)<1.2$. Following the same HEALPix partition described above, we assign each binary pair to a calibration or held-out validation region based on the sky position of its first component, yielding 39,885 calibration pairs and 10,357 held-out validation pairs.

\begin{figure}[!htbp]
\centering
\includegraphics[width=.48\linewidth]{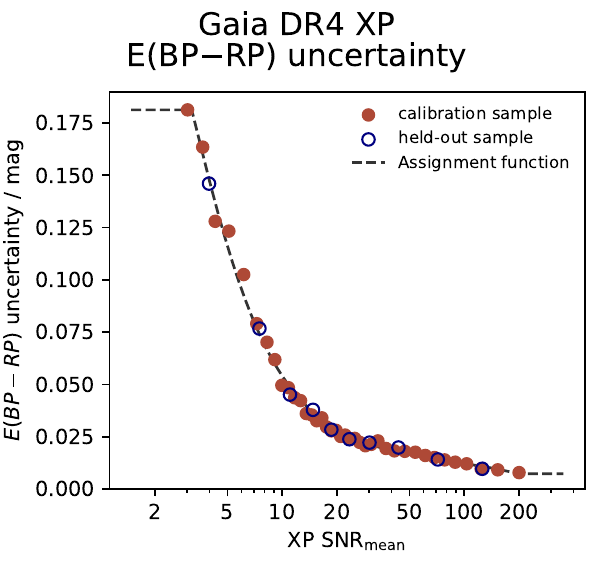}
\caption{Similar to Figure~\ref{fig:feh_unc}, but for the empirical uncertainties in $E(BP-RP)$ derived from wide-binary pairs, as a function of the lower XP spectral S/N of the two components, whose S/N ratio differs by a factor of less than 1.2.}
\label{fig:ebr_unc}
\end{figure}

We sort the calibration pairs by $\min(\texttt{xp\_snr\_mean}_1,\texttt{xp\_snr\_mean}_2)$ and group them into bins of 1,000 pairs. In each bin, we iteratively apply $3\sigma$ clipping to the reddening differences, $\Delta E=E_1(BP-RP)-E_2(BP-RP)$. Assuming negligible differential reddening between the two components and independent measurement errors of comparable magnitude (Section~\ref{sec:uwb_dr4}), we estimate the reddening uncertainty of an individual star as $\mathrm{std}(\Delta E)/\sqrt{2}$ using the retained pairs. The resulting empirical uncertainties are fitted using the same prescription as in Equation~\eqref{eq:empirical_uncertainty_poly} (Figure~\ref{fig:ebr_unc}). For each star, we evaluate the fitted relation at its own \texttt{xp\_snr\_mean} and report the resulting uncertainty in \texttt{ebprp\_unc}.

\begin{table}[!htbp]
\centering
\caption{Coefficients and signal-to-noise limits for the continuous XP uncertainty relations in Equation~\eqref{eq:empirical_uncertainty_poly}.}
\label{tab:uncertainty_coefficients}
\resizebox{\linewidth}{!}{%
\begin{tabular}{lllrrrrrrrrr}
\hline
Quantity & Class & [Fe/H] group & \texttt{xp\_snr\_mean}$_{\rm lo}$ & \texttt{xp\_snr\_mean}$_{\rm hi}$ & $m$ & $h$ & $c_0$ & $c_1$ & $c_2$ & $c_3$ & $c_4$ \\
\hline
{[Fe/H]} & Dwarf & Poor & $17.054$ & $330.439$ & $1.875461$ & $0.643630$ & $-0.871069$ & $-0.567680$ & $0.174901$ & $0.148116$ & $-0.130343$ \\
{[Fe/H]} & Dwarf & Intermediate & $24.538$ & $484.927$ & $2.041882$ & $0.643794$ & $-1.112031$ & $-0.430404$ & $0.094965$ & $0.084009$ & $-0.006716$ \\
{[Fe/H]} & Dwarf & Rich & $21.076$ & $496.384$ & $1.897543$ & $0.798275$ & $-1.090264$ & $-0.615362$ & $0.207495$ & $0.229890$ & $-0.172843$ \\
{[Fe/H]} & Giant & Poor & $19.676$ & $362.330$ & $1.926521$ & $0.632583$ & $-0.947111$ & $-0.741910$ & $0.362073$ & $0.250530$ & $-0.190468$ \\
{[Fe/H]} & Giant & Intermediate & $24.849$ & $473.968$ & $1.849027$ & $0.826722$ & $-0.993942$ & $-0.685464$ & $0.023192$ & $0.349277$ & $-0.042912$ \\
{[Fe/H]} & Giant & Rich & $47.860$ & $422.084$ & $2.152843$ & $0.472556$ & $-1.341605$ & $-0.340210$ & $0.075388$ & $0.018010$ & $0.053294$ \\
$T_{\rm eff}$ & Dwarf & All & $7.152$ & $492.578$ & $1.685710$ & $1.006765$ & $2.082409$ & $-0.484167$ & $-0.046178$ & $-0.029285$ & $0.328173$ \\
$T_{\rm eff}$ & Giant & All & $15.274$ & $526.225$ & $1.804113$ & $0.917059$ & $2.077109$ & $-0.746062$ & $0.254493$ & $0.267442$ & $-0.091732$ \\
$\log g$ & Dwarf & All & $22.327$ & $492.561$ & $2.001452$ & $0.691009$ & $-0.927381$ & $-0.326074$ & $0.033202$ & $0.043824$ & $0.051538$ \\
$\log g$ & Giant & All & $19.316$ & $526.249$ & $1.804059$ & $0.917132$ & $-0.432479$ & $-0.938177$ & $-0.081231$ & $0.502527$ & $-0.012276$ \\
{[$\alpha$/Fe]} & Dwarf & Poor & $70.136$ & $230.000$ & $2.187074$ & $0.340802$ & $-1.204390$ & $-0.183393$ & $-0.090254$ & $0.077167$ & $0.158876$ \\
{[$\alpha$/Fe]} & Dwarf & Intermediate & $53.671$ & $300.000$ & $2.246805$ & $0.436518$ & $-1.476707$ & $-0.245610$ & $0.309634$ & $0.073648$ & $-0.100652$ \\
{[$\alpha$/Fe]} & Dwarf & Rich & $66.953$ & $300.000$ & $2.239820$ & $0.407736$ & $-1.627618$ & $-0.161102$ & $0.487152$ & $0.058335$ & $-0.265476$ \\
{[$\alpha$/Fe]} & Giant & Poor & $83.991$ & $300.000$ & $2.264427$ & $0.341494$ & $-1.295527$ & $-0.155120$ & $0.053785$ & $-0.003202$ & $0.071682$ \\
{[$\alpha$/Fe]} & Giant & Intermediate & $59.800$ & $400.000$ & $2.242152$ & $0.463674$ & $-1.351262$ & $-0.188515$ & $0.174681$ & $-0.001389$ & $-0.040827$ \\
{[$\alpha$/Fe]} & Giant & Rich & $120.000$ & $300.000$ & $2.314765$ & $0.366819$ & $-1.284988$ & $-0.018158$ & $0.082280$ & $-0.047668$ & $-0.119582$ \\
{[C/Fe]} & Giant & Poor & $19.416$ & $160.541$ & $1.738085$ & $0.472216$ & $-0.767625$ & $-0.220071$ & $0.072857$ & $0.090018$ & $-0.032879$ \\
{[C/Fe]} & Dwarf & Poor & $19.676$ & $123.454$ & $1.693640$ & $0.393334$ & $-0.897354$ & $-0.203022$ & $0.101528$ & $-0.017465$ & $-0.043468$ \\
$E(BP-RP)$ & All & All & $3.182$ & $200.141$ & $1.390638$ & $0.910698$ & $-1.613862$ & $-0.622472$ & $0.442180$ & $-0.084383$ & $-0.258355$ \\
\hline
\end{tabular}}
\par\tablecomments{The metal-poor, intermediate-metallicity, and metal-rich groups are defined by $\mathrm{[Fe/H]}<-0.5$, $-0.5\leq\mathrm{[Fe/H]}\leq0$, and $\mathrm{[Fe/H]}>0$, respectively. The resulting uncertainties are expressed in K for $T_{\rm eff}$, mag for $E(BP-RP)$, and dex for the remaining parameters. The tabulated values are rounded, whereas the full-precision coefficients and limits are used in the catalog. For $\mathrm{[C/Fe]}$ uncertainties at $\mathrm{[Fe/H]}\geq-0.5$, see Table~\ref{tab:cfe_fixed}.}
\end{table}

\bibliographystyle{aasjournalv7}
\bibliography{ref}

\end{document}